\pdfoutput=1
\documentclass[a4paper,UKenglish,cleveref,autoref,thm-restate]{lipics-preprint}

\hideLIPIcs
\nolinenumbers
\makeatletter
\let\@oddfoot\@empty
\makeatother

\usepackage{float,paralist}
\usepackage{bm}
\usepackage{xspace}
\usepackage[table]{xcolor}
\usepackage{stmaryrd}
\usepackage{booktabs}
\usepackage{tikz}
\usetikzlibrary{positioning,calc,arrows,decorations.pathmorphing,decorations.pathreplacing}

\newcommand{\cZ}{{\mathcal Z}}

\newcommand{\Z}{{\mathbb Z}}

\newcommand{\bv}{\boldsymbol{v}\xspace}

\newcommand{\Thm}[1]{\hyperref[thm:#1]{Theorem\,\ref*{thm:#1}}} %

\newcommand{\Cor}[1]{\hyperref[cor:#1]{Corollary~\ref*{cor:#1}}} %

\newcommand{\dom}{\boldsymbol{dom}\xspace}
\newcommand{\X}{\boldsymbol{{X}}\xspace}
\newcommand{\Y}{\boldsymbol{{Y}}\xspace}
\renewcommand{\Z}{\boldsymbol{{Z}}\xspace}
\newcommand{\x}{\boldsymbol{{x}}\xspace}
\newcommand{\y}{\boldsymbol{{y}}\xspace}
\newcommand{\z}{\boldsymbol{{z}}\xspace}

\newcommand{\sem}[1]{{\llbracket{}{#1}\rrbracket}}

\renewcommand{\phi}{\varphi}
\renewcommand{\S}{\mathbb{S}\xspace}

\newcommand{\kenum}{$k$-\textsc{Clique Enumeration Conjecture}\xspace}
\newcommand{\ksring}{$(\S,k)$-\textsc{Clique Conjecture}\xspace}

\newcommand{\klboolean}{$(k,l)$-\textsc{Hyperclique Conjecture}\xspace}

\newcommand{\ktrivial}{$(\top,k)$-\textsc{Clique Conjecture}\xspace}
\newcommand{\ktrop}{$(\mathbb{T},k)$-\textsc{Clique Conjecture}\xspace}
\newcommand{\kcomb}{\textsc{Combinatorial} $k$-\textsc{Clique Conjecture}\xspace}
\newcommand{\triangleConj}{\textsc{Triangle Conjecture}\xspace}
\newcommand{\minweightkclique}{\textsc{Min-Weight }$k$-\textsc{Clique Conjecture}\xspace}
\newcommand{\wed}{wed}

\newcommand{\embs}{\twoheadrightarrow}

\newcommand{\var}{\boldsymbol{var}\xspace}

\usetikzlibrary{fit}
\usetikzlibrary{calc}
\usetikzlibrary{trees}
\newcommand{\convexpath}[2]{
  [
  create hullcoords/.code={
    \global\edef\namelist{#1}
    \foreach [count=\counter] \nodename in \namelist {
      \global\edef\numberofnodes{\counter}
      \coordinate (hullcoord\counter) at (\nodename);
    }
    \coordinate (hullcoord0) at (hullcoord\numberofnodes);
    \pgfmathtruncatemacro\lastnumber{\numberofnodes+1}
    \coordinate (hullcoord\lastnumber) at (hullcoord1);
  },
  create hullcoords
  ]
  ($(hullcoord1)!#2!-90:(hullcoord0)$)
  \foreach [
  evaluate=\currentnode as \previousnode using \currentnode-1,
  evaluate=\currentnode as \nextnode using \currentnode+1
  ] \currentnode in {1,...,\numberofnodes} {
    let \p1 = ($(hullcoord\currentnode) - (hullcoord\previousnode)$),
    \n1 = {atan2(\y1, \x1) + 90}, %
    \p2 = ($(hullcoord\nextnode) - (hullcoord\currentnode)$),
    \n2 = {atan2(\y2, \x2) + 90}, %
    \n{delta} = {Mod(\n2-\n1,360) - 360}
    in
    {arc [start angle=\n1, delta angle=\n{delta}, radius=#2]}
    -- ($(hullcoord\nextnode)!#2!-90:(hullcoord\currentnode)$)
  }
}

\newcommand{\copies}{\mathop{copies}}

\usetikzlibrary{arrows.meta}

\title{Lower Bounds and Linear-Time Dichotomies for Conjunctive Queries with Functional Dependencies and Partition Constraints}
\titlerunning{Lower Bounds and Linear-Time Dichotomies for CQs with FDs and PCs}

\author{Kyle Deeds}{Boston University, USA}{}{}{}
\author{Timo Camillo Merkl}{Max Planck Institute for Software Systems, Germany \and TU Wien, Austria}{}{}{}
\author{Daniel Paul-Pena}{The University of Sydney, Australia \and University of California, Santa Cruz, USA}{}{}{}
\author{C. Seshadhri\footnote{Supported by NSF DMS-2023495, CCF-1740850, 2402572.}}{University of California, Santa Cruz, USA}{}{}{}
\author{Vaishali Surianarayanan}{Yale University, USA \and University of California, Santa Cruz, USA}{}{}{}
\authorrunning{K. Deeds et al.}
\Copyright{Kyle Deeds, Timo Camillo Merkl, Daniel Paul-Pena, C. Seshadhri, and Vaishali Surianarayanan}

\ccsdesc[500]{Theory of computation~Database theory}
\keywords{Fine-Grained Complexity, Sum-Product Queries, Lower Bounds, Query Evaluation}

\begin{document}

\hypersetup{pdfsubject={Preprint}}
\maketitle

\begin{abstract}
Consider the classic problem of answering conjunctive queries with output variables over databases with functional dependencies (FDs). We study the problem of answering such queries with constant delay after \emph{linear-time} preprocessing. We prove a complete dichotomy theorem for such queries, resolving an open problem from Carmeli $\&$ Kr\"{o}ll (2020).
Assuming standard fine-grained complexity conjectures, a query with FDs can be answered with constant delay after linear-time preprocessing by a combinatorial algorithm if and only if it is FD-free-connex. (For full queries the dichotomy holds for arbitrary algorithms.)
Our methods also apply to queries over relations with partition constraints (PCs), yielding a complete linear-time dichotomy for this setting as well.
All of our results extend to sum-product queries over arbitrary commutative semirings, thereby capturing counting and optimization variants of query answering.
Our main technical contribution is an extension of the clique embedding technique to FD-respecting hyperclique embeddings. This technique handles databases with FDs, and yields insight into queries that previous techniques could not manage, thereby leading to our precise dichotomy theorems.

\end{abstract}

\noindent\textbf{Note to readers.}
This paper was written before the refutation of the ZeroClique Hypothesis and recent advances
on minimum-weight clique and hyperclique problems. Readers should take these developments
into account when interpreting the conditional lower bounds. The authors are preparing an updated
version of the paper that addresses their implications for our results.
\par\medskip

\section{Introduction}

The complexity of answering conjunctive queries is a fundamental question in databases. The classic focus has been on understanding when polynomial time or fixed-parameter tractable (FPT) algorithms are feasible. There is a rich history of dichotomy theorems that characterize queries that can be answered in polynomial/FPT time. These characterizations define a ``complexity'' measure $c$ of the query (such as treewidth), and prove that queries can be solved in time $O(N^{f(c)})$ while any algorithm must run in time at least $\Omega(N^{f'(c)})$ (where $N$ is the database size and $f,f'$ are some functions where $f'(c)\leq c\leq f(c)$)~\cite{GrScSe01, Marx21, DBLP:journals/jacm/Marx13, DBLP:journals/jacm/Grohe07}.

For modern datasets with billions of rows, polynomial time solvability is not a practical notion of efficiency. We often require linear (or near linear) time algorithms. We wish to characterize queries $Q$ and databases $D$, where the answers to $Q$ can be enumerated with constant delay after $\Theta(|D|)$ time preprocessing.
For convenience, we use the phrase ``solve $Q$ in linear time'' when such enumeration is possible.
A recent paradigm on ``fine-grained complexity'' has provided conjectures and tools to prove hardness for linear-time algorithms~\cite{AbWi14,DBLP:conf/icalp/FanKZ23}.

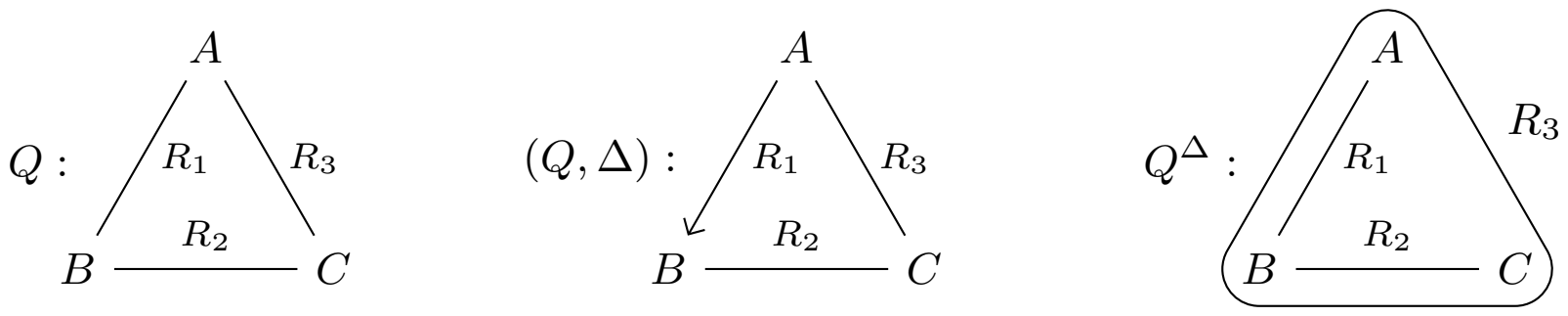
\begin{figure}[htbp]
\centering
\begin{tikzpicture}[scale = 0.5,font=\footnotesize, edge_label/.style={font=\scriptsize}]

  \begin{scope}[shift={(0,0)}]
    \node[] (A) at (90:2) {$A$};
    \node[] (B) at (210:2) {$B$};
    \node[] (C) at (330:2) {$C$};

    \draw[-] (A) -- node[right,edge_label] {$R_1$} (B);
    \draw[-] (B) -- node[above,edge_label] {$R_2$} (C);
    \draw[-] (C) -- node[right,edge_label] {$R_3$} (A);

    \node at (170:2.3) {$Q:$};
  \end{scope}

  \begin{scope}[shift={(8,0)}]
    \node[] (A) at (90:2) {$A$};
    \node[] (B) at (210:2) {$B$};
    \node[] (C) at (330:2) {$C$};

    \draw[->, >={Straight Barb}] (A) -- node[right,edge_label] {$R_1$} (B);
    \draw[-] (B) -- node[above,edge_label] {$R_2$} (C);
    \draw[-] (C) -- node[right,edge_label] {$R_3$} (A);

    \node at (170:2.7) {$(Q,\Delta):$};

    \end{scope}

    \begin{scope}[shift={(16,0)}]
    \node[] (A) at (90:2) {$A$};
    \node[] (B) at (210:2) {$B$};
    \node[] (C) at (330:2) {$C$};

    \draw[-] (A) -- node[right,edge_label] {$R_1$} (B);
    \draw[-] (B) -- node[above,edge_label] {$R_2$} (C);
    \node (r3) at (2,1) {$R_3$};

    \node at (170:2.7) {$Q^\Delta:$};

    \draw[opacity=1] \convexpath{A,C,B}{0.5cm};
  \end{scope}

\end{tikzpicture}
\caption{The cyclic triangle query $Q\leftarrow R_1(A,B), R_2(B,C), R_3(C,A)$. After adding the FD $\Delta: A \to B$, we can extend $R_3$ to obtain an acyclic query $Q^\Delta$.}
\label{fig:intro-triangle}
\end{figure}

A simple example illustrates this point.
Consider the classic case of acyclic Boolean or full queries $Q$, which
can be solved in linear time, using the classic Yannakakis' algorithm \cite{DBLP:conf/vldb/Yannakakis81}.
Acyclicity is critical; consider the cyclic triangle query $Q$ to the left of Figure~\ref{fig:intro-triangle}.
Deciding whether this query has an answer is clearly equivalent to detecting a triangle in a (colored) graph. The latter problem is conjectured to not be solvable in (near-)linear time (called the \emph{Triangle Detection Conjecture}~\cite{AbWi14}). Under this conjecture, we conclude that there is a cyclic query that cannot be solved in linear time.
Brault-Baron extended this idea to \emph{all} cyclic queries, proving that a query $Q$ is solvable in linear time only if it is acyclic, assuming established fine-grained complexity conjectures~\cite{DBLP:phd/hal/BraultBaron13}.
Bagan, Durand, and Granjean generalize these results to queries with output variables~\cite{DBLP:conf/csl/BaganDG07}. They defined a concept called ``free-connexity'' that is the equivalent to ``acyclicity'' for queries with output variables. In the same vein as the above dichotomy, they (conditionally) proved that $Q$ can be solved in linear time iff $Q$ is free-connex.
The focus of our paper is on proving analogous linear-time dichotomy theorems, when the database $D$ has richer structure.

{\it Functional Dependencies} (FDs) are common in databases, where some attributes completely determine other attributes in a table. Under FDs, it turns out that the (a)cyclic dichotomy does not hold.
Let us revisit the triangle query $Q$ in Figure~\ref{fig:intro-triangle}.
The database has three binary relations $R_1(A,B), R_2(B,C), R_3(C,A)$, where $A,B,C$ denote the attributes. Suppose there is an FD $R_1\colon A \to B$. In this case, we can actually solve the query $Q$ in linear time. For each tuple $(a,c)$ of $R_3$, because of the FD $R_1$, there is a unique choice for $B$. We can then query the relation $R_2$ to see if these choices lead to a triangle. So the linear-time hardness for cyclic queries can be defeated if the database has FDs.

A natural question, first posed by Carmeli and Kr\"{o}ll (henceforth CK), is to characterize the hardness of queries in databases with FDs \cite{DBLP:journals/mst/CarmeliK20}. They defined the notion of ``FD-free-connex'' queries, and proved that all such queries can be solved in linear time. Let us give a high-level definition; formal definitions appear in Section~\ref{sec:prelims}. Recall that a query $Q$ is acyclic if there exists a join tree for $Q$. Suppose the query $Q(\X_0)$ has output variables $\X_0$. Then, $Q$ is \textit{free-connex} if $Q$ remains acyclic when adding $Q(\X_0)$ as an additional body atom.

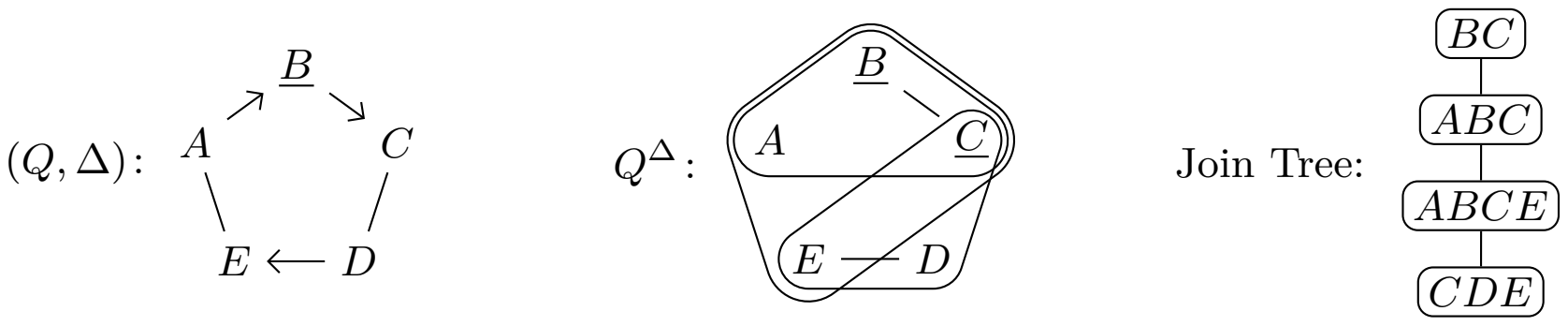
\begin{figure}
  \centering
    \begin{tikzpicture}[scale = 1.35, font=\footnotesize]

        \node (A) at (0,0) {
        \begin{tikzpicture}[scale = .3,font=\footnotesize]
            \node (A) at (-198:2.5) {$A$};
            \node (B) at (-270:2.5) {$\underline{B}$};
            \node (C) at (-342:2.5) {$C$};
            \node (D) at (-54:2.5) {$D$};
            \node (E) at (-126:2.5) {$E$};

            \draw[->, >={Straight Barb}] (A) -- (B);
            \draw[->, >={Straight Barb}] (B) -- (C);
            \draw (C) -- (D);
            \draw[->, >={Straight Barb}] (D) -- (E);
            \draw (E) -- (A);
        \end{tikzpicture}
        };
        \node at (A.west) {$(Q,\Delta)\colon\quad\quad\quad$};

        \node (A) at (3,0) {
        \begin{tikzpicture}[scale = .3,font=\footnotesize]
            \node (A) at (-198:2.5) {$A$};
            \node (B) at (-270:2.5) {$\underline{B}$};
            \node (C) at (-342:2.5) {$\underline{C}$};
            \node (D) at (-54:2.5) {$D$};
            \node (E) at (-126:2.5) {$E$};

            \draw[opacity=1] \convexpath{E,A,B,C}{1cm};
            \draw[opacity=1] \convexpath{A,B,C}{.85cm};
            \draw[opacity=1] \convexpath{C,D,E}{.7cm};

            \draw (B) -- (C);
            \draw (D) -- (E);
        \end{tikzpicture}
        };
        \node at (A.west) {$Q^{\Delta}\colon\quad\quad$};

        \node[draw, rounded corners=3pt, inner sep=2pt] (J0) at (6.2,0.675)
    {$BC$};

        \node[draw, rounded corners=3pt, inner sep=2pt] (J1) at (6.2,0.225)
    {$ABC$};

        \node[draw, rounded corners=3pt, inner sep=2pt] (J2) at (6.2,-0.225)
            {$ABCE$};

        \node[draw, rounded corners=3pt, inner sep=2pt] (J3) at (6.2,-0.675)
            {$CDE$};

        \draw (J0) -- (J1);
        \draw (J1) -- (J2);
        \draw (J2) -- (J3);

        \node[anchor=east] at (5.75,0) {Join Tree:\;};

    \end{tikzpicture}
  \caption{Going from $Q$ to $Q^{\Delta}$ based on FDs $\Delta$ shown as arrows. Output variables are underlined.}
  \label{fig:deltaTransform}
\end{figure}

CK generalized these notions for FDs. Given $Q$ and FDs $\Delta$, we create a new query $Q^\Delta$ as follows. Every relation in $Q$ is extended by taking all FDs. Suppose the relation $R$ involves the attribute set $\X$,
and there is an FD $\X' \rightarrow \Y$ such that $\X' \subseteq \X$ (all bold letters denote subsets of attributes). Then we extend $R$ by adding $\Y$ to its attributes. Consider the example $(Q,\Delta)$ in Figure~\ref{fig:intro-triangle}. The relation $R_3$ extends via $A \rightarrow B$ to contain all of $A,B,C$. While $Q$ is a cycle, the query $Q^\Delta$ that we obtain is acyclic.
Figure~\ref{fig:deltaTransform} gives an example of a cyclic query $Q$ with FDs $\Delta$ whose extension $Q^{\Delta}$ is free-connex.
The relation $R(E,A)$ extends to contain $B$ and $C$. We also perform a similar extension of output variables, to get to $Q^\Delta(B,C)$ from $Q(B)$.

CK defined a query--FD pair $(Q,\Delta)$ to be FD-free-connex if $Q^\Delta$ is free-connex. For many non-free-connex queries $Q$ (which are unlikely to be solvable in linear time), $Q^\Delta$ can be free-connex.
They showed that all FD-free-connex
queries can be solved in linear time over database that adhere to the FDs.
CK conjectured that FD-free-connexity characterizes the dichotomy, and proved hardness for special cases (when $Q^\Delta$ is acyclic or the FDs are unary). We resolve their conjecture for combinatorial algorithms. A corollary of our main result is:

\begin{theorem}\label{thm:main-fd} Assume the \kcomb~\cite{DBLP:conf/soda/LincolnWW18, DBLP:conf/icalp/FanKZ23}.
Let $Q$ be a conjunctive query, $\Delta$ be a set of FDs, and $D$ be a database satisfying $\Delta$.
The answers to $Q$ over $D$ can be enumerated with $O(1)$ delay and $O(|D|)$ preprocessing by a combinatorial algorithm iff $(Q,\Delta)$ is FD-free-connex.
\end{theorem}

The \kcomb~\cite{DBLP:conf/soda/LincolnWW18, DBLP:conf/icalp/FanKZ23} states there is no $O(n^{k-\epsilon})$ time combinatorial algorithm that can find a $k$-clique in a graph. While ``combinatorial algorithm'' is imprecisely defined, it is standard terminology in the complexity theory literature, and refers to algorithms that do not perform fast matrix multiplication or algebraic approaches.
When $Q$ is full, our conditional lower bounds instead rely on fine-grained conjectures believed to hold for arbitrary algorithms, so the dichotomy is non-combinatorial in this special case.
For more general queries, a reader who is dissatisfied with lower bounds that only hold relative to combinatorial algorithms is referred to Section~\ref{sec:semiring}: there, we lift our results to sum-product queries over semirings, where (for sufficiently hard semirings) the analogues of the \kcomb (e.g., finding minimal weight cliques) are believed to hold for arbitrary algorithms.

We expand the linear-time dichotomies in two directions. In Section~\ref{sec:pc}, we show that this dichotomy can be extended to conjunctive queries under partition constraints, a novel database statistic introduced in \cite{DBLP:conf/icdt/DeedsM25}. In Section~\ref{sec:semiring}, we extend these results to Sum-Product Queries (SPQs) which replace boolean logic with semiring arithmetic, and we show that this dichotomy holds for arbitrary algorithms under certain choices of semiring.

\smallskip

\textbf{A Dichotomy for Queries with Partition Constraints.} Recent work of Deeds--Merkl introduces the notion of \emph{Partition Constraints} (PCs), a generalization of both FDs from the database community and the notion of degeneracy from the graph theory community~\cite{DBLP:conf/icdt/DeedsM25}.
Databases satisfying PCs can be partitioned into subdatabases that each provide a different set of (relaxed) FDs.
In essence, this partitioning reveals underlying structure that only holds on subsets of the data.
For example, a special case of a PC enabling FDs for a relation $R(A,B)$ is depicted in Figure~\ref{fig:pc-example-intro}.
There are no FDs that hold on $R$ but $R$ can be partitioned into $R_A$ and $R_B$ such that the FD $A\rightarrow B$ holds on $R_A$ while the FD $B\rightarrow A$ holds on $R_B$.
When applied to graph data, PCs capture the notion of low \emph{degeneracy}.
This parameter is often small in heavily skewed graphs like social networks, and it is bounded for all minor-closed families.
Thus, understanding how PCs affect the runtime of conjunctive query evaluation is of particular interest when one (or multiple) of the body atoms of the query corresponds to the edge of such a graph.
A large body of work has demonstrated the theoretical and practical impact on the running time of subgraph counting~\cite{tixier2017combining, BePaSe20, BeGiLe+22, Se23, GiLeSh+23, PaSe25b, PaSe25}.

\usetikzlibrary{matrix}
\begin{figure}[t]
\centering

\begin{tikzpicture}[
    every node/.style={font=\small},
    cell/.style={
        minimum width=0.55cm,
        minimum height=0.42cm,
        inner sep=0pt,
        anchor=center
    }
]

\node at (0,0) {$R$};
\node at (3.3,0) {$R_A$};
\node at (6.6,0) {$R_B$};

\matrix (R) [
    matrix of nodes,
    nodes={cell},
    row sep=0pt,
    column sep=0pt,
    anchor=north
] at (0,-0.40) {
A &
|[fill=gray!15]| $a_1$ &
|[fill=gray!15]| $a_2$ &
|[fill=gray!30]| $a_3$ &
|[fill=gray!30]| $a_3$ \\
B &
|[fill=gray!15]| $b_1$ &
|[fill=gray!15]| $b_1$ &
|[fill=gray!30]| $b_2$ &
|[fill=gray!30]| $b_3$ \\
};

\draw (R-1-1.north east) -- (R-2-1.south east);

\draw (R-1-1.south west) -- (R-1-5.south east);

\matrix (RA) [
    matrix of nodes,
    nodes={cell},
    row sep=0pt,
    column sep=0pt,
    anchor=north
] at (3.3,-0.40) {
A &
|[fill=gray!15]| $a_1$ &
|[fill=gray!15]| $a_2$ \\
B &
|[fill=gray!15]| $b_1$ &
|[fill=gray!15]| $b_1$ \\
};

\draw (RA-1-1.north east) -- (RA-2-1.south east);
\draw (RA-1-1.south west) -- (RA-1-3.south east);

\matrix (RB) [
    matrix of nodes,
    nodes={cell},
    row sep=0pt,
    column sep=0pt,
    anchor=north
] at (6.6,-0.40) {
A &
|[fill=gray!30]| $a_3$ &
|[fill=gray!30]| $a_3$ \\
B &
|[fill=gray!30]| $b_2$ &
|[fill=gray!30]| $b_3$ \\
};

\draw (RB-1-1.north east) -- (RB-2-1.south east);
\draw (RB-1-1.south west) -- (RB-1-3.south east);

\node at (0,-1.80) {\textbf{(a)} No FD};
\node at (3.3,-1.80) {\textbf{(b)} FD: $A \to B$};
\node at (6.6,-1.80) {\textbf{(c)} FD: $B \to A$};
\end{tikzpicture}

\caption{
A simple example of a PC: $R$ can be partitioned into
$R_A$ and $R_B$, each satisfying a FD.
}
\label{fig:pc-example-intro}
\end{figure}

In Section~\ref{sec:pc}, we define a notion of \emph{PC-free-connex} for a combination of a conjunctive query $Q$ and a set of partition constraints $\Gamma$,
and we show that our hardness proof can be extended to this setting:

\begin{theorem}\label{thm:main-pc} Assume the \kcomb.
Let $Q$ be a conjunctive query, $\Gamma$ be a set of PCs, and $D$ be a database satisfying $\Gamma$.
The answers to $Q$ over $D$ can be enumerated with $O(1)$ delay and $O(|D|)$ preprocessing by a combinatorial algorithm iff $(Q,\Gamma)$ is PC-free-connex.
\end{theorem}

\begin{figure}[htbp]
\centering

\begin{subfigure}[b]{0.48\textwidth}
  \centering
  \resizebox{\linewidth}{!}{%
  \begin{tikzpicture}[scale=0.5, font=\footnotesize, edge_label/.style={font=\scriptsize}]

    \begin{scope}[shift={(0,0)}]
      \node[] (A) at (135:1.5) {$A$};
      \node[] (B) at (45:1.5) {$B$};
      \node[] (C) at (315:1.5) {$C$};
      \node[] (D) at (225:1.5) {$D$};

      \draw[double] (A) -- node[above,edge_label] {$R_1$} (B);
      \draw[-] (B) -- node[left,edge_label] {$R_2$}  (C);
      \draw[double] (C) -- node[below,edge_label] {$R_3$} (D);
      \draw[-] (D) --node[left,edge_label] {$R_4$}  (A);
    \end{scope}

    \begin{scope}[shift={(5,2)}]
      \node[] (A) at (135:1.5) {$A$};
      \node[] (B) at (45:1.5) {$B$};
      \node[] (C) at (315:1.5) {$C$};
      \node[] (D) at (225:1.5) {$D$};

      \draw[->, >={Straight Barb}] (A) -- (B);
      \draw[-] (B) -- (C);
      \draw[<-, >={Straight Barb}] (C) -- (D);
      \draw[-] (D) -- (A);
    \end{scope}
    \draw[->] (2,0) -- (3,1.5);

    \begin{scope}[shift={(5,-2)}]
      \node[] (A) at (135:1.5) {$A$};
      \node[] (B) at (45:1.5) {$B$};
      \node[] (C) at (315:1.5) {$C$};
      \node[] (D) at (225:1.5) {$D$};

      \draw[->, >={Straight Barb}] (A) -- (B);
      \draw[-] (B) -- (C);
      \draw[->, >={Straight Barb}] (C) -- (D);
      \draw[-] (D) -- (A);
    \end{scope}
    \draw[->] (2,0) -- (3,-1.5);

    \begin{scope}[shift={(10,2)}]
      \node[] (A) at (135:1.5) {$A$};
      \node[] (B) at (45:1.5) {$B$};
      \node[] (C) at (315:1.5) {$C$};
      \node[] (D) at (225:1.5) {$D$};

      \draw[-] (A) -- (B);
      \draw[-] (C) -- (D);
      \draw[-] (B) -- (C);
      \draw[opacity=1] \convexpath{A,B,C,D}{0.5cm};
    \end{scope}
    \draw[->] (7,2) -- (8,2);

    \begin{scope}[shift={(10,-2)}]
      \node[] (A) at (135:1.5) {$A$};
      \node[] (B) at (45:1.5) {$B$};
      \node[] (C) at (315:1.5) {$C$};
      \node[] (D) at (225:1.5) {$D$};

      \draw[-] (A) -- (B);
      \draw[-] (C) -- (D);
      \draw[opacity=1] \convexpath{A,B,D}{0.5cm};
      \draw[opacity=1] \convexpath{B,C,D}{0.4cm};
    \end{scope}
    \draw[->] (7,-2) -- (8,-2);

  \end{tikzpicture}%
  }
  \caption{PCs leading to acyclic queries.}
  \label{fig:acyclic_square}
\end{subfigure}\hfill
\begin{subfigure}[b]{0.48\textwidth}
  \centering
  \resizebox{\linewidth}{!}{%
  \begin{tikzpicture}[scale=0.5, font=\footnotesize, edge_label/.style={font=\scriptsize}]

    \begin{scope}[shift={(0,0)}]
      \node[] (A) at (135:1.5) {$A$};
      \node[] (B) at (45:1.5) {$B$};
      \node[] (C) at (315:1.5) {$C$};
      \node[] (D) at (225:1.5) {$D$};

      \draw[double] (A) -- node[above,edge_label] {$R_1$} (B);
      \draw[-] (B) -- node[left,edge_label] {$R_2$}  (C);
      \draw[-] (C) -- node[below,edge_label] {$R_3$} (D);
      \draw[double] (D) --node[left,edge_label] {$R_4$}  (A);
    \end{scope}

    \begin{scope}[shift={(5,3.5)}]
      \node[] (A) at (135:1.5) {$A$};
      \node[] (B) at (45:1.5) {$B$};
      \node[] (C) at (315:1.5) {$C$};
      \node[] (D) at (225:1.5) {$D$};

      \draw[->, >={Straight Barb}] (A) -- (B);
      \draw[-] (B) -- (C);
      \draw[-] (C) -- (D);
      \draw[->, >={Straight Barb}] (D) -- (A);
    \end{scope}
    \draw[->] (2,0) -- (3,3);

    \begin{scope}[shift={(5,0)}]
      \node[] (A) at (135:1.5) {$A$};
      \node[] (B) at (45:1.5) {$B$};
      \node[] (C) at (315:1.5) {$C$};
      \node[] (D) at (225:1.5) {$D$};

      \draw[<-, >={Straight Barb}] (A) -- (B);
      \draw[-] (B) -- (C);
      \draw[-] (C) -- (D);
      \draw[->, >={Straight Barb}] (D) -- (A);
    \end{scope}
    \draw[->] (2,0) -- (3,0);

    \begin{scope}[shift={(5,-3.5)}]
      \node[] (A) at (135:1.5) {$A$};
      \node[] (B) at (45:1.5) {$B$};
      \node[] (C) at (315:1.5) {$C$};
      \node[] (D) at (225:1.5) {$D$};

      \draw[->, >={Straight Barb}] (A) -- (B);
      \draw[-] (B) -- (C);
      \draw[-] (C) -- (D);
      \draw[<-, >={Straight Barb}] (D) -- (A);
    \end{scope}
    \draw[->] (2,0) -- (3,-3);

    \begin{scope}[shift={(10,3.5)}]
      \node[] (A) at (135:1.5) {$A$};
      \node[] (B) at (45:1.5) {$B$};
      \node[] (C) at (315:1.5) {$C$};
      \node[] (D) at (225:1.5) {$D$};

      \draw[-] (A) -- (B);
      \draw[-] (B) -- (C);
      \draw[opacity=1] \convexpath{A,B,C,D}{0.5cm};
      \draw[opacity=1] \convexpath{A,B,D}{0.35cm};
    \end{scope}
    \draw[->] (7,3.5) -- (8,3.5);

    \begin{scope}[shift={(10,0)}]
      \node[] (A) at (135:1.5) {$A$};
      \node[] (B) at (45:1.5) {$B$};
      \node[] (C) at (315:1.5) {$C$};
      \node[] (D) at (225:1.5) {$D$};

      \draw[-] (A) -- (B);
      \draw[-] (D) -- (A);
      \draw[opacity=1] \convexpath{A,B,C}{0.5cm};
      \draw[opacity=1] \convexpath{A,C,D}{0.4cm};
    \end{scope}
    \draw[->] (7,0) -- (8,0);

    \begin{scope}[shift={(10,-3.5)}]
      \node[] (A) at (135:1.5) {$A$};
      \node[] (B) at (45:1.5) {$B$};
      \node[] (C) at (315:1.5) {$C$};
      \node[] (D) at (225:1.5) {$D$};

      \draw[-] (B) -- (C);
      \draw[-] (C) -- (D);
      \draw[opacity=1] \convexpath{A,B,D}{0.4cm};
    \end{scope}
    \draw[->] (7,-3.5) -- (8,-3.5);

  \end{tikzpicture}%
  }
  \caption{PCs leading to cyclic queries}
  \label{fig:cyclic_square}
\end{subfigure}

\caption{Example of a simple query in which adding some partition constraints (double-edges) leads to acyclic and cyclic queries. For each partition constraint, we need to consider all the combinations of functional dependencies that can appear.}
\label{fig:square_examples}
\end{figure}
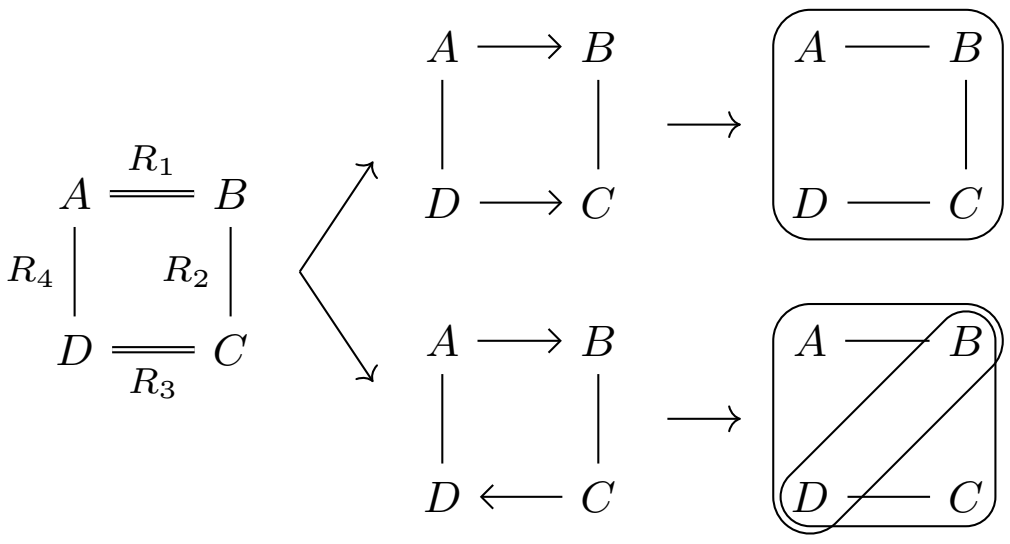
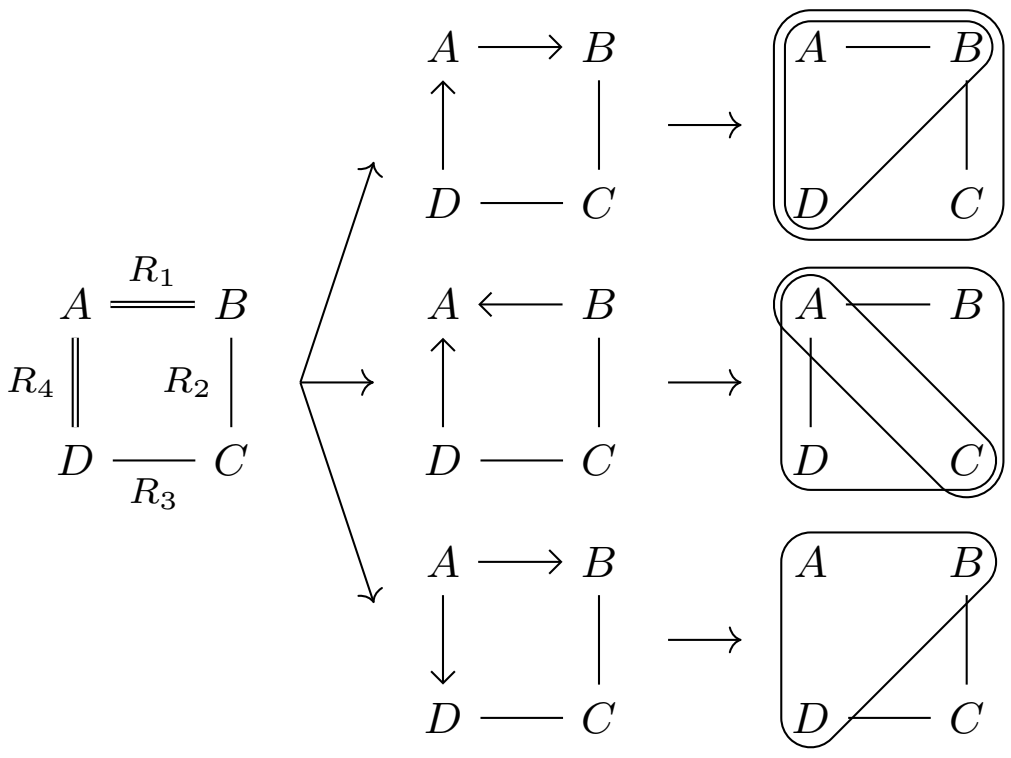

Let us briefly illustrate PC-free-connexity and how subtle differences can impact the linear-time solvability of queries with PCs.
Intuitively, we define PC-free-connex simply by reducing the notion back to FD-free-connex by ``unpacking'' the PCs into FDs.
Essentially, we do this to consider the structure of any of the subdatabases.
For that matter, consider the Boolean query $Q$ in \cref{fig:square_examples} representing a 4-cycle.
Let us first consider the left side and assume there are PCs $\Gamma$ on the relations $R_1(A, B)$ and $R_3(D,C)$, indicated by the double-edges.
We can ``unpack'' these PCs by replacing them with FDs: On $R_1$ either with $A\rightarrow B$ or $B\rightarrow A$ and on $R_3$ either with $D\rightarrow C$ or $C \rightarrow D$.
This leads to $4$ different sets of FDs to consider (we omitted the two isomorphic cases in the figure).
For each, we can verify that the query together with the FDs is FD-free-connex.
In this case we call $(Q,\Gamma)$ PC-free-connex and $Q$ can be solved in linear time over databases that satisfy $\Gamma$.

However (see the right side), if instead of the PC on $R_3(D,C)$ we would have a PC on $R_4(A,D)$, the picture is quite different.
Again, we would ``unpack'' the PCs and consider $4$ different sets of FDs (one was omitted in the figure because it is isomorphic to another case).
This time, the combination $\Delta\colon A\rightarrow B, A\rightarrow D$ results in a cyclic query $Q^\Delta$.
Therefore, $(Q,\Gamma)$ is \emph{not} PC-free-connex and $Q$ \emph{cannot} be solved in linear time over databases satisfying~$\Gamma$.

\textbf{Sum-Product Queries.}
While our dichotomies for conjunctive queries assume combinatorial algorithms, we can remove this assumption by considering a modest extension to CQs,  \emph{sum-product queries} (SPQs) \cite{DBLP:conf/pods/KhamisNR16, DBLP:conf/pods/GreenKT07, DBLP:conf/icalp/FanKZ23}. In Section~\ref{sec:semiring}, we lift all of our results to this setting. SPQs let us capture richer tasks such as counting the answers to a query, computing the provenance of answers, or finding minimal weight answers.
For the latter task (i.e., SPQs over the tropical semiring), the dichotomy holds for arbitrary algorithms under the \minweightkclique and the \kenum:

\begin{theorem}\label{thm:main-sr} Assume the \minweightkclique and the \kenum for all $k$.
Let $Q$ be a sum-product query over the tropical semiring, $\Gamma$ be a set of PCs (or FDs), and $D$ be a database satisfying $\Gamma$.
The answers to $Q$ over $D$ can be enumerated with $O(1)$ delay and $O(|D|)$ preprocessing iff $(Q,\Gamma)$ is PC-free-connex.
\end{theorem}

The \minweightkclique~\cite{DBLP:conf/icalp/AbboudWW14} states there is no $O(n^{k-\epsilon})$ time algorithm that can find minimal weight $k$-cliques in a weighted graph and the \kenum~\cite{DBLP:journals/corr/abs-2404-04369, DBLP:conf/stoc/BringmannG25} states there is no $O(n^{k-\epsilon}+|OUT|)$ algorithm for outputting all $|OUT|$ many $k$-cliques of a graph.

\textbf{Summary.}
Table~\ref{tab:dichotomies} summarizes the linear-time preprocessing and constant-delay enumeration dichotomies studied here, from acyclicity through free-connexity, FD-free-connexity, and PC-free-connexity.
Green cells mark our results, and a star indicates lower bounds restricted to combinatorial algorithms.

\begin{table}[t]
\centering
\small
\renewcommand{\arraystretch}{1.25}

\begin{tabular}{c c c c c}
\toprule
\textbf{Query} &
\textbf{Output Vars} &
\textbf{Data Constraint} &
\textbf{Linear Time} &
\textbf{Dichotomy} \\
\midrule

CQ & None & None
& Acyclic~\cite{DBLP:conf/vldb/Yannakakis81}
& $\checkmark$~\cite{DBLP:phd/hal/BraultBaron13} \\

CQ & Yes & None
& Free-connex
& $\checkmark$~\cite{DBLP:conf/csl/BaganDG07} \\

CQ & Yes & Unary FD
& FD-free-connex
& $\checkmark$~\cite{DBLP:journals/mst/CarmeliK20} \\

CQ & Yes & FD
& FD-free-connex~\cite{DBLP:journals/mst/CarmeliK20}
& \cellcolor{green!10} $\checkmark^*$(Theorem~\ref{thm:main-fd}) \\

CQ & Yes & PC
& \cellcolor{green!10} PC-free-connex
& \cellcolor{green!10} $\checkmark^*$(Theorem~\ref{thm:main-pc}) \\

SPQ & Yes & PC
& \cellcolor{green!10} PC-free-connex
& \cellcolor{green!10} $\checkmark$(Theorem~\ref{thm:main-sr}) \\

\bottomrule
\end{tabular}

\caption{Linear-time preprocessing and constant-delay enumeration dichotomies.
Green cells indicate new results and * denotes results restricted to combinatorial algorithms.}
\vspace{-20pt}
\label{tab:dichotomies}
\end{table}

\textbf{Structure of the paper.}
In Section~\ref{sec:prelims}, we define the notation and concepts used throughout the paper.
Then, in Section~\ref{sec:emb}, we formally introduce FD-respecting hyperclique embeddings and discuss what lower bounds they imply.
In Section~\ref{sec:fd}, we use these embeddings to derive the main dichotomy result for FDs.
These techniques and results are then lifted to PCs in Section~\ref{sec:pc}, also establishing the dichotomy there.
In Section~\ref{sec:semiring}, we generalize all of our results to sum-product queries over commutative semirings.
We conclude in Section~\ref{sec:conclusion}.
Proofs are deferred to the appendix.

\subsection{On the potential refutations of fine-grained complexity conjectures} \label{sec:refute}

This paper was written before the refutation of the ZeroClique Hypothesis and recent advances on minimum-weight clique and hyperclique problems. We use numerous complexity conjectures in our theorems and to the best our knowledge,
the \minweightkclique and \klboolean may have been refuted~\cite{AlWi26, Fi26}.

Even with these refutations, many of our lower bound results remain valid.

\begin{asparaitem}
    \item Embeddings still translate algorithms for evaluating queries to algorithms for finding/enumerating cliques. The main lower bound, \Thm{lower}, can be phrased using the assumed runtime of clique counting as a parameter. For example, consider the second statement in \Thm{lower}. We could have written:  If $k$-clique enumeration requires $n^{f(k)}$ preprocessing, then the query $Q$ cannot be solved using $O(N^{f(k)/\wed(\phi) - \epsilon})$ preprocessing. Therefore, if $\wed(\phi) < f(k)$, there cannot be a linear time algorithm for processing the query $Q$.
    Even if an $n^{0.99k}$ time $k$-clique enumeration algorithm is found, embeddings where $k< 100$ (i.e., embeddings of small cliques) and embeddings where $\wed(\phi) < 0.99k$ (i.e., embeddings where the cliques nodes are sufficiently spread out) still lead to super-linear lower bounds. A similar weakening works for the other statements of \Thm{lower}.
    \item Our structural characterizations are unconditional. A query–FD pair is FD-free-connex iff it admits no non-pathological FD-respecting clique embedding, as established in \Cor{characterization}. The analogous characterization holds for partition constraints is \Cor{existEmbPc}. These unconditional results identify exactly when embedding obstructions exist.
     \item Our main dichotomy about combinatorial algorithms for conjunctive queries under FD and PCs (\Thm{main-pc}) is conditioned on the \kcomb. This conjecture has not been falsified, since the breakthrough algorithms use algebraic techniques.
    \item The distinction between algorithms specialized to particular semirings and semiring-oblivious algorithms remains important. Our results focus on algorithms that work uniformly over arbitrary commutative semirings, treating annotations as opaque values and combining them through the supplied semiring operations. The algebraic techniques underlying the refutations~\cite{AlWi26,Fi26} do not work for arbitrary semirings. Our semiring-preserving reductions remain applicable to lower bounds in this setting, under the corresponding restricted hardness assumptions.
\end{asparaitem}

\section{Preliminaries} \label{sec:prelims}

\textbf{Conjunctive Queries.}
We fix an infinite domain $\dom$ and denote (sets of) variables/attributes by uppercase letters $X$ ($\X$ for sets) and (tuples of) domain values by lowercase letters $x\in \dom^{X} (\x\in \dom^{\X})$.
Given a second set of variables $\Y$, we denote the projection of $\x$ onto $\X\cap\Y$ with $\x[\Y]$.

A \textit{conjunctive query} (or simply \textit{query}) $Q$ is an expression of the form
$$Q(\X_0)\leftarrow R_1(\X_1), \dots, R_r(\X_r)$$
where $R_1,\dots,R_r$ are unique relation symbols (i.e., we disallow self-joins) and $\X_0,\dots,\X_r$ are variables. Each term $R_i(\X_i)$ on the right hand side is a body atom, and $Q(\X_0)$ is referred to as the head with output variables $\X_0$. We denote the variables of $Q$ as $\var(Q):=\X_1\cup\dots\cup \X_r$, and we require $\X_0\subseteq \var(Q)$. Further, a query is \textit{full} when $\X_0=\var(Q)$ and \textit{Boolean} when $\X_0=\emptyset$.

Each atom of the query, $R_i(\X_i)$, corresponds to a finite relation $R^D_i\subseteq \dom^{\X_i}$. A database $D$ (for $Q$) is a collection of such relations. We express the runtime of algorithms as a function in the size of the database defined as $N:=|D|:=\sum_i|R^D_i|$. Lastly, we denote the evaluation of a conjunctive query $Q$ over a database $D$ as $\sem{Q}\subseteq \dom^{\X_0}$ where

$$
\sem{Q}^D:=\left\{\bm x[\bm X_0] \middle| \bm x\in \dom^{\var(Q)} \text{ such that } \bm x[\bm X_1]\in R_1^D, \dots, \bm x[\bm X_r]\in R_r^D \right\}
$$

Usually, we omit the superscript $D$ from $\sem{Q}^D$ and $R_i^D$ when it is clear from context.

For a relation $R(\X)$, we denote \textit{functional dependencies} (FDs) by $\delta= R\colon \Z \rightarrow \Y$ (or simply $\Z\rightarrow \Y$) where $\Z\subseteq \Y \subseteq \X$.
When $|\Z|=1$, we call them \textit{simple}.
The relation $R(\X)$ satisfies $\delta$, written $R\vDash \delta$, when $(\x[\Z]=\x'[\Z])\Rightarrow (\x[\Y]=\x'[\Y])\,\,\forall \,\,\x,\x'\in R$.
Let $\Delta$ be a set of FDs for the relations $R_i$ in $Q$.
We say a database $D$ satisfies $\Delta$, written $D\vDash \Delta$, when the relations satisfy the FDs $\delta\in \Delta$ that mention them.

Given a query $Q$ and Fds $\Delta$, we aim to enumerate $\sem{Q}$ with constant delay after $O(N^c)$ time preprocessing. %
That is,
for databases $D\vDash \Delta$ and
after an $O(N^c)$ preprocessing phase, we enumerate the tuples of $\sem{Q}$ without repetition and with constant delay between outputs.

\textbf{Acyclicity and Algorithms.}
We follow the approach of~\cite{DBLP:journals/mst/CarmeliK20} to enumerate query results with constant delay after a linear-time preprocessing phase.
Suppose that we are given a query, $Q(\X_0)\leftarrow R_1(\X_1), \dots, R_r(\X_r)$, and a set of FDs, $\Delta=\{R_{i_j}\colon \Z_j\rightarrow \Y_j\mid j\}$.
We first create an extended version of the query $Q^\Delta$ that encodes the FDs into the structure of the query. We begin by extending each relation's variable set $\X_i\subseteq \var(Q)$ by iteratively applying the FDs in $\Delta$ until we reach a fixpoint. In other words, $\X^{\Delta}_i$ is the minimal set $\X_i\subseteq \X^{\Delta}_i \subseteq \var(Q)$ such that if $\Z_j\subseteq \X^{\Delta}_i$ then $\Y_j\subseteq \X^{\Delta}_i$, for all $j$.
Then, we extend $Q$ to
$Q^{\Delta}(\X_0^{\Delta})\leftarrow R^{\Delta}_1(\X^{\Delta}_1), \dots, R^{\Delta}_r(\X^{\Delta}_r).$
Naturally, given a database $D\vDash \Delta$, we can construct a database $D^\Delta$ where $R^\Delta_i$ is the join of $R_i$ together with all $R_{i_j}$ projected onto $\Y_j$ for the $j$ where $\Y_j\subseteq \X_i^{\Delta}$. Importantly, the size of the database does not increase, i.e. $|D^\Delta|=|D|$, and computing $\sem{Q^\Delta}$ is equivalent to computing $\sem{Q}$. Specifically,
$$\sem{Q}^D = \left\{\x^{\Delta}_0[\X_0] \middle| \x^{\Delta}_0\in \sem{Q^{\Delta}}^{D^{\Delta}}\right\}.$$

Next, we will check whether the resulting $Q^\Delta$ is \textit{acyclic}, and, if so, we will use Yannakakis' algorithm to evaluate it~\cite{DBLP:conf/vldb/Yannakakis81}. We say that a query $Q$ is \textit{acyclic} when there exists a tree $T=(V,E)$ and labeling $\chi\colon V\rightarrow 2^{\var(Q)}$ such that (1) for all $i\geq 1$ there exists a $v\in V$ such that $\X_i\subseteq \chi(v)$, (2) for all $v\in V$ there exists a $i\geq 1$ such that $\chi(v)\subseteq \X_i$, and (3) for all $X\in \var(Q)$ the nodes $\chi^{-1}(X):=\{v\in V\mid X\in \chi(v)\}$ that contain $X$ form a connected subtree of $T$.
In that case, we call $(T,\chi)$ a join tree of $Q$.
Note that $(T,\chi)$ is often called a width 1 tree decomposition but its existence is equivalent to that of a join tree. Further, we can use $(T,\chi)$ in essentially the same way we can use join trees.
We say $Q(\X_0)$ is \textit{free-connex} when there exists a join tree $(T,\chi)$ such that $\chi(V'):=\bigcup_{v\in V'}\chi(v)=\X_0$ for some connected nodes $V'\subseteq V(T)$.
$\sem{Q}$ can be enumerated with constant delay after linear-time preprocessing when $Q$ is free-connex \cite{DBLP:conf/vldb/Yannakakis81, DBLP:conf/csl/BaganDG07, DBLP:conf/pods/KhamisNR16, DBLP:journals/jcss/PichlerS13}.
We call a query $Q$ together with FDs $\Delta$ FD-acyclic (resp. FD-free-connex) when $Q^{\Delta}$ is acyclic (resp. free-connex).
$\sem{Q}^D$ can be enumerated with constant delay after linear-time preprocessing for databases $D\vDash \Delta$ when $(Q,\Delta)$ is FD-free-connex \cite{DBLP:journals/mst/CarmeliK20}.

\begin{example}
Consider the query $Q(B)\leftarrow R_1(A,B), \dots, R_5(E,A)$ together with the FDs $\Delta=\{A\rightarrow B, B\rightarrow C, D\rightarrow E \}$ depicted in Figure~\ref{fig:deltaTransform}.
Then, $Q^{\Delta}$ is computed by extending body atoms and the head using $\Delta$.
For example, $R_5(E,A)$ becomes $R^{\Delta}_5(E,A,B,C)$ as $EA^{\Delta}=EABC$.
The output variables of $Q^{\Delta}$ are $B^{\Delta}=BC$.
$Q^{\Delta}$ is free-connex (and, therefore, $(Q,\Delta)$ is FD-free-connex by definition) due to the depicted join tree .
Thus, $\sem{Q}$ can be enumerated with constant delay after linear-time preprocessing for databases where $D\vDash \Delta$.
However, this is not the case for arbitrary databases as $Q$ is cyclic.
\end{example}

\textbf{Fine-Grained Complexity.}
The lower bounds in this work are derived relative to fine-grained complexity assumptions which we define here.
For $k>l\geq 2$, a $(k,l)$-hyperclique is the hypergraph $H_{k,l}:=([k],\binom{[k]}{l})$ where $[k]:=\{1,\dots,k\}$ is the set of hyperclique nodes (usually later denoted as $c_1,\dots,c_k$) and $\binom{[k]}{l}$ is the set of all $l$-element subsets of $[k]$.
In the following conjectures, we have a host hypergraph $G=(V,E)$, and we aim to detect/list $(k,l)$-hypercliques within it.
A set of $k$ vertices, $K\in \binom{V}{k}$, forms a $(k,l)$-hyperclique within $G$ iff $e\in E$ for every $l$-element subset $e\in\binom{K}{l}$, and we denote the set of such hypercliques as $H_{k,l}(G)$. When $l=2$, we are simply interested in standard cliques and we write $K_k$ for $H_{k,2}$.

We use the following conjectures parameterized by $k,l$ where $n:=|V|$:
\begin{itemize}
    \item \triangleConj: Given a graph $G=(V,E)$, deciding whether $G$ contains a triangle ($K_3(G)$ is non-empty) cannot be done in time $n^{2+o(1)}$.
    \item \kcomb: No \emph{combinatorial} algorithm can decide whether a given graph $G=(V,E)$ contains a $k$-clique ($K_k(G)$ is non-empty) in time $O(n^{k-\epsilon})$ for any $\epsilon> 0$.
    \item \kenum: Given a graph $G=(V,E)$, a listing of $K_k(G)$ cannot be computed in time $O(n^{k-\epsilon}+|K_k(G)|)$ for any $\epsilon> 0$.
    \item \klboolean (for $k>l\geq 3$): Given a hypergraph $G=(V,E)$, deciding whether $G$ contains a $(k,l)$-hyperclique ($H_{k,l}(G)$ is non-empty) cannot be done in time $O(n^{k-\epsilon})$ for any $\epsilon> 0$.
\end{itemize}

These conjectures are standard in fine-grained complexity, and we briefly outline their relationship to prior work here. The \klboolean conjecture for $k>l\geq 3$ was established in \cite{DBLP:conf/soda/LincolnWW18}, and the hardness of the \kenum conjecture is established in \cite{DBLP:journals/corr/abs-2404-04369, DBLP:conf/stoc/BringmannG25} based on the ZeroClique Hypothesis. The \triangleConj is equivalent to the boolean matrix multiplication conjecture \cite{DBLP:journals/lmcs/BringmannC25} and essentially conjectures that the matrix multiplication exponent $\omega$ is strictly greater than 2.
The \kcomb~\cite{DBLP:conf/soda/LincolnWW18, DBLP:conf/icalp/FanKZ23} is restricted to \emph{combinatorial} algorithms, i.e., algorithms that do not use non-combinatorial techniques like fast matrix multiplication. This restriction is necessary as, non-combinatorially, a $k$-clique can be detected in time $O(n^{\omega k/3})=o(n^{k})$ \cite{nevsetvril1985complexity}. While the notion of a combinatorial algorithm is informal, lower bounds conditioned on the \kcomb still constitute a strong barrier for the algorithmic techniques used in practice.
Of course, if any of the other conjectures fail due to a combinatorial algorithm, then the \kcomb must also fail for some $k$.

\textbf{Computation Model.}
We assume the RAM model where each cell holds a single domain element.
We omit the single log factor associated with looking up tuples from relations or sorting them and write upper bounds as $O$ rather than $\tilde O$.
We focus solely on the data complexity of queries in this work, so we assume queries and dependencies to be fixed.

\section{Embeddings and Lower Bounds for Queries with Functional Dependencies}
\label{sec:emb}

Graph embeddings were first introduced in \cite{DBLP:journals/jacm/Marx13} to prove the computation hardness of conjunctive query answering for classes of queries with unbounded submodular width.
Then, in \cite{DBLP:conf/icalp/FanKZ23}, \textit{clique embeddings} were used to derive \textit{fine-grained} lower bounds for individual queries.
We follow suit and introduce FD-respecting hyperclique embeddings to derive fine-grained lower bounds for queries with functional dependencies (FDs).
We define them as follows:

\begin{definition}
\label{def:emb}
    Let $Q(\X_0)\leftarrow R_1(\X_1), \dots, R_r(\X_r)$ be a query, $\Delta$ a set of FDs, and $k\geq 3$ an integer.
    Let $\phi$ be a function $\phi\colon 2^{[k]}\rightarrow 2^{\var(Q)}$ where $\phi(C)=\bigcup_{c\in C}\phi(c)$ and we write $$\forall X\in \var(Q)\colon \phi^{-1}(X):=\{c\colon X\in \phi(c)\}, \quad \forall \X\subseteq \var(Q)\colon \phi^{-1}(\X):=\bigcup_{X\in \X}\phi^{-1}(X).$$
    $\phi$ is a \emph{FD-respecting ($H_{k,l}$-)hyperclique embedding} (or simply \emph{embedding}) into $(Q,\Delta)$ when:
    \begin{enumerate}
        \item For all $c\in [k]$, the set of variables $\phi(c)$ is connected\footnote{As usual, by connected we mean that the induced hypergraph $H=(\phi(v),\{\X_i\cap \phi(v)\mid i\})$ is connected.} in $Q$.
        \item\label{item:cover} For all $e\in \binom{[k]}{l}$, either $e\subseteq \phi^{-1}(\X_0)$ or there is a body atom $R_i(\X_i)$ such that $e\subseteq \phi^{-1}(\X_i)$.
        For $Q$ or one such $i$ we say $R_i$ (resp. $Q$) \emph{covers} $e$.
        \item\label{item:fd} For every $\Z\rightarrow \Y\in \Delta$, we have $\phi^{-1}(\Y)\subseteq \phi^{-1}(\Z)$.
    \end{enumerate}
    The weak edge depth of $\phi$ is $\wed(\phi):=\max_{i\geq 1}|\phi^{-1}(\X_i)|$.
\end{definition}

Intuitively, an embedding does the following: (1) it maps cliques nodes to connected regions in $Q$, (2) it maps each clique edge to some atom in $Q$, and (3) it respects each embedding $\Z\rightarrow \Y\in \Delta$ by having all clique nodes mapped to $\Y$ also already be mapped to $\Z$.
The weak edge depth is the maximum number of nodes mapped to a single body atom.

Note that this definition is equivalent to the ones given in \cite{DBLP:journals/jacm/Marx13, DBLP:conf/icalp/FanKZ23} when $l=2, \Delta=\emptyset,$ and $ \X_0=\emptyset$.
The novelty comes from allowing hypercliques, item~\eqref{item:fd}, and allowing the head to cover edges as well.
Not all embeddings are equally well suited to derive lower bounds, and we call the following embeddings pathological because they do not yield lower bounds:
\begin{definition}
    An embedding $\phi$ is \emph{pathological} if either of the following statements hold:
    \begin{enumerate}
        \item $wed(\phi)=k$
        \item $\phi^{-1}(\X_0)=[k]$ and there exists an edge $e\in\binom{[k]}{l}$ that is covered by the head $Q$.
    \end{enumerate}
    We write $\phi\colon H_{k,l}\embs (Q,\Delta)$ to denote \emph{non-pathological} embeddings.
\end{definition}

Put differently, no body atom should contain all hyperclique nodes, and the head is only allowed to contain all hyperclique when it is \textit{not} used to cover an edge. %
We illustrate the definition of embeddings with a concrete example query-FD pair taken from~\cite[Example 6]{DBLP:journals/mst/CarmeliK20}.

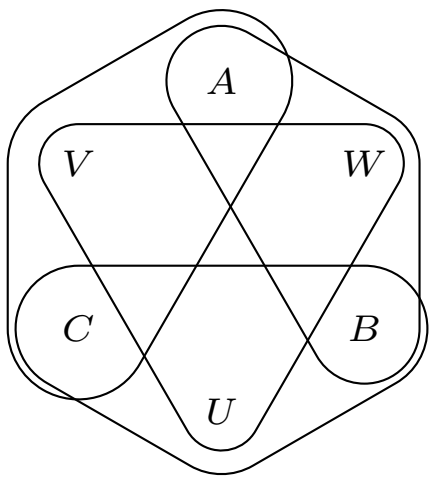
\begin{figure}
	\begin{minipage}[b]{0.30\textwidth}
		\begin{figure}[H]
			\centering
			\begin{tikzpicture}[scale = .52,font=\scriptsize]

				\node (A) at (90:2.1) {$A$};
				\node (W) at (30:2.1) {$W$};
				\node (B) at (-30:2.1) {$B$};
				\node (U) at (-90:2.1) {$U$};
				\node (C) at (-150:2.1) {$C$};
				\node (V) at (150:2.1) {$V$};

				\draw[opacity=1] \convexpath{A,W,B}{.7cm};
				\draw[opacity=1] \convexpath{B,U,C}{.8cm};
				\draw[opacity=1] \convexpath{C,V,A}{.9cm};
				\draw[opacity=1] \convexpath{U,V,W}{.5cm};
			\end{tikzpicture}
			\caption{Query $Q_{h}$.}
			\label{fig:hexquery-intro}
		\end{figure}
	\end{minipage}
	\hfill
	\begin{minipage}[b]{0.36\textwidth}

		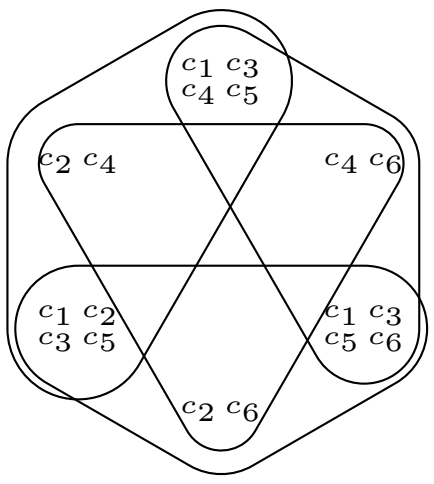
\begin{figure}[H]
			\centering
			\begin{tikzpicture}[scale = .52,font=\scriptsize]

				\node (A) at (90:2.1) {$\begin{smallmatrix} c_1\,c_3\\c_4\,c_5\end{smallmatrix}$};
				\node (W) at (30:2.1) {$\begin{smallmatrix} c_4\,c_6\end{smallmatrix}$};
				\node (B) at (-30:2.1) {$\begin{smallmatrix} c_1\,c_3\\c_5\,c_6\end{smallmatrix}$};
				\node (U) at (-90:2.1) {$\begin{smallmatrix} c_2\,c_6\end{smallmatrix}$};
				\node (C) at (-150:2.1) {$\begin{smallmatrix} c_1\,c_2\\c_3\,c_5\end{smallmatrix}$};
				\node (V) at (150:2.1) {$\begin{smallmatrix} c_2\,c_4\end{smallmatrix}$};

				\draw[opacity=1] \convexpath{A,W,B}{.7cm};
				\draw[opacity=1] \convexpath{B,U,C}{.8cm};
				\draw[opacity=1] \convexpath{C,V,A}{.9cm};
				\draw[opacity=1] \convexpath{U,V,W}{.5cm};

			\end{tikzpicture}
			\caption{$H_{6,3}$-emb. for $(Q_{h},\Delta)$.}
			\label{fig:hexemb}

		\end{figure}
	\end{minipage}
	\hfill
	\begin{minipage}[b]{0.30\textwidth}

		\begin{figure}[H]
			\centering
			\begin{tikzpicture}[scale = .3,font=\scriptsize]

				\node (A) at (0,4) {$\underline{A}$};
				\node (B) at (0,0) {$\underline{B}$};
				\node (E) at (4,2) {$E$};
				\node (C) at (8,4) {$\underline{C}$};
				\node (D) at (8,0) {$\underline{D}$};

				\draw (A) -- (B);
				\draw (A) -- (E);
				\draw (B) -- (E);
				\draw (E) -- (C);
				\draw (E) -- (D);
				\draw (C) -- (D);

			\end{tikzpicture}
			\caption{Query $Q_{\Join}$.}
			\label{fig:bowtiequery}

		\end{figure}
	\end{minipage}
\end{figure}

\begin{example}
\label{ex:hex}
    Consider the query
    $Q_{h}()\leftarrow R_1(A,W,B), R_2(B,U,C), R_3(C,V,A), R_4(U,V,W)$
    depicted in Figure~\ref{fig:hexquery-intro} together with the functional dependencies
    \begin{align*}
    \Delta=\{&R_1\colon AW\rightarrow AWB, \, WB\rightarrow AWB, \, AB\rightarrow AWB, \\
    &R_2\colon BU\rightarrow BUC, \, UC\rightarrow BUC, \, BC\rightarrow BUC,\\
    &R_3\colon CV\rightarrow CVA, \, VA\rightarrow CVA, \, CA\rightarrow CVA\}.
    \end{align*}
    Figure~\ref{fig:hexemb} depicts a $H_{6,3}$-embedding $\phi\colon H_{6,3} \embs (Q_{h},\Delta)$ where $C:=\{c_1,\dots,c_6\}$ are the clique nodes of $H_{6,3}$ and each variable $X\in \var(Q_{h})$, has been replaced with the set of clique nodes assigned to it, $\phi^{-1}(X)$.
    For instance, $\phi^{-1}(A)=\{c_1,c_3,c_4,c_5\}$ and $\phi^{-1}(V)=\{c_2,c_4\}$.
    One can check that the 3 properties of embeddings given in Definition~\ref{def:emb} are satisfied. First, every variable forms a connected subset of the query. For property~\eqref{item:cover}, note that $\phi^{-1}(AWB)=C-c_2, \phi^{-1}(BUC)=C-c_4, \phi^{-1}(CVA)=C-c_6$. Thus, any $e\in \binom{C}{3}$ such that $e\neq \{c_2,c_4,c_6\}$ is covered by $R_1$, $R_2$, or $R_3$, while $\{c_2,c_4,c_6\}$ is covered by $R_4$.
    To check property~\eqref{item:fd}, we go through all dependencies $\delta\in \Delta$, and check that every clique node contained in the RHS occurs in the LHS.
    E.g., $\phi^{-1}(AW) = C-c_2\supseteq C-c_2-c_4 = \phi^{-1}(B)$ and $\phi^{-1}(AB) = C-c_2\supseteq \{c_4,c_6\} = \phi^{-1}(W)$.
    All other cases are symmetric.
    The embedding is non-pathological as $\wed(\phi)=5<6$.
\end{example}

Given a (non-pathological) embedding $\phi\colon H_{k,l}\embs (Q,\Delta)$, the following theorem demonstrates how to use the embedding to reduce the problem of detecting or listing hypercliques in a host hypergraph $G$ to answering $Q$, achieving the following lower bounds.

\begin{restatable}{theorem}{thmlower}
\label{thm:lower}
Let $Q(\X_0)$ be a query, $\Delta$ a set of functional dependencies, and $\epsilon>0$.
The following implications hold:
    \begin{enumerate}

        \item If a $\phi\colon K_3\embs (Q,\Delta)$ exists: $\sem{Q}$ cannot be enumerated with $O(1)$ delay after $|D|^{1+o(1)}$ time preprocessing assuming the \triangleConj.
        \item If a $\phi\colon K_k\embs (Q,\Delta)$ s.t.\ $\phi^{-1}(\X_0)=[k]$ exists: $\sem{Q}$ cannot be enumerated with $O(1)$ delay after $O(|D|^{k/\wed(\phi)-\epsilon})$ time preprocessing assuming the \kenum.
        \item If a $\phi\colon K_k\embs (Q,\Delta)$ s.t.\ $\phi^{-1}(\X_0)\subsetneq[k]$ exists: $\sem{Q}$ cannot be enumerated by a combinatorial algorithm with $O(1)$ delay after $O(|D|^{k/\wed(\phi)-\epsilon})$ time preprocessing assuming the \kcomb.
        \item If a $\phi\colon H_{k,l}\embs (Q,\Delta)$ s.t.\ $l\geq 3$ exists: $\sem{Q}$ cannot be enumerated with $O(1)$ delay after $O(|D|^{k/\wed(\phi)-\epsilon})$ time preprocessing assuming the \klboolean.
    \end{enumerate}
\end{restatable}

Note that embeddings which match claims (1), (2), or (4) lead to lower bounds for any class of algorithms, while claim (3) only rules out combinatorial algorithms.
In Section~\ref{sec:semiring}, we show that for sum-product queries over certain semirings (e.g., when searching for minimal weight answers), the lower bound of claim (3) extends to arbitrary algorithms.

We now return to Example~\ref{ex:hex} to illustrate the lower-bound consequences of Theorem~\ref{thm:lower}, and then give a second example showing how output variables affect the
bound.
Note that the query-FD pair of Example~\ref{ex:hex} was left unclassified in previous works \cite[Example 6]{DBLP:journals/mst/CarmeliK20}.

\begin{example}
\label{ex:hex-lower}
	Consider the query, FDs, and embedding from Example~\ref{ex:hex}.
    Applying Theorem~\ref{thm:lower}~(4) with $\phi$ ensures that for any $\epsilon>0$, enumerating $\sem{Q}$ with constant delay cannot be done after only $O(N^{6/5-\epsilon})$ time preprocessing unless the \klboolean fails.
    In particular, an algorithm requiring only linear-time preprocessing is unlikely, barring a major advance in hyperclique finding algorithms.
    Notice that $\phi$ can also be seen as a $K_6$-clique embedding $\phi\colon K_6 \embs (Q_{h},\Delta)$.
    However, in that case, we could only apply Theorem~\ref{thm:lower}~(3) and derive a lower bound for combinatorial algorithms relative to the \kcomb.
    In particular, a linear-time preprocessing constant delay algorithm for $\sem{Q}$ would only lead to a $O(n^5)$ algorithm for detecting $K_6$-cliques. No combinatorial algorithm that can achieve this is known, but the best known algorithm leverages fast matrix multiplication and achieves the runtime $O(n^{2\omega})\leq O(n^{4.75})$, where $\omega$ is the matrix multiplication exponent \cite{DBLP:conf/soda/AlmanDWXXZ25, nevsetvril1985complexity}.
    Thus, clique embeddings are not enough to derive a lower bound for $(Q_{h},\Delta)$ that holds for arbitrary algorithms. Instead, we need to apply hyperclique embeddings.
\end{example}

A further example shows how accounting for output variables results in tighter bounds

\begin{example}
Consider the query $Q_{\Join}(A,B,C,D)$
depicted in Figure~\ref{fig:bowtiequery} without any functional dependencies.
Further, consider the simple $K_5$-embedding $\phi\colon c_1\mapsto A, c_2\mapsto B,\dots, c_5\mapsto E,$
where $C=\{c_1,\dots c_5\}$ represent the clique nodes of $K_5$.
Then, naturally, edges involving $c_5$ are covered by body atoms of $Q_{\Join}$.
However, the 4 edges $c_1c_3, c_1c_4, c_2c_3, c_2c_4$ cannot be covered by body atoms.
Instead, they are covered by the head $Q_{\Join}$.
Nevertheless, as $\phi\colon K_5\embs Q_{\Join}$, we can apply Theorem~\ref{thm:lower}~(3).
Thus, it is unlikely that a combinatorial algorithm can enumerate $\sem{Q_{\Join}}$ with constant delay after $O(N^{2.5-\epsilon})$ time preprocessing.
This lower bound is tight as, e.g., generic join can be used to compute $\sem{Q_{\Join}}$ in $O(N^{2.5})$ time \cite{DBLP:journals/sigmod/NgoRR13}.
Further, note that the Boolean version $Q_{\Join}()$ is solvable in $O(N^{1.5})$ time, demonstrating the necessity of incorporating output variables into the embedding.
\end{example}

In the remainder of this section, we briefly outline how to achieve the lower bounds of \cref{thm:lower}.
That is, we construct a canonical database instance $D_G\vDash \Delta$ such that computing $\sem{Q}^{D_G}$ is equivalent to listing (or detecting) the $H_{k,l}$-hypercliques in $G$. Consequently, any algorithm that evaluates $Q$ sufficiently quickly would violate our fine-grained complexity assumptions.
W.l.o.g., we assume that $G$ is $k$-partite, i.e., $V=V_1\cup \dots\cup V_k$, and each $(k,l)$-hyperclique within $G$ contains exactly one vertex from each partition.
We expand more on why this is justified in the appendix.

\begin{definition}
\label{def:instance}
    Let $\phi\colon H_{k,l}\embs (Q,\Delta)$ be an embedding where $Q(\X_0)\leftarrow R_1(\X_1), \dots, R_r(\X_r)$ is a query.
    Further, let $G=(V,E)$ be a $k$-partite host hypergraph with $V=V_1\cup \dots\cup V_k$.
    Then, $D_G$ is the database consisting of the following tables:
    \[
    R_i:=\left\{
    (\bv_i[\phi^{-1}(X)])_{X\in \X_i}
    \,\middle|\,
    \begin{array}{r}
    \bv_i\in V^{\phi^{-1}(\X_i)} \text{ such that }
    \bv_i[c]\in V_c \text{ for all } c\in \phi^{-1}(\X_i),\\
    \text{ and } \bv_i[e]\in E \text{ for all } e\in \binom{[k]}{l}
    \text{ covered by } R_i
    \end{array}
    \right\}.
    \]
\end{definition}

Intuitively, $D_G$ encodes assignments of the hyperclique positions to vertices of $G$.
For each atom $R_i(\X_i)$, we choose vertices for the positions in $\phi^{-1}(\X_i)$, project this assignment to the variables of $\X_i$, and retain it only when all hyperedges covered by $R_i$ occur in $G$.
The connectedness condition on $\phi$ ensures that for answers to $Q$, these positions are consistent across all variables, while the FD-respecting condition ensures that $D_G\vDash\Delta$.
Consequently, a full query assignment corresponds to a vector of $k$ vertices satisfying all edges enforced by the body atoms.
Any remaining edges covered by the head can be checked after evaluating $\sem{Q}$, so query answers yield the desired hypercliques.

\section{Linear Time Dichotomy for Queries with Functional Dependencies}
\label{sec:fd}

In the following, we prove that a query $Q$ with functional dependencies (FDs) $\Delta$ can be enumerated with constant delay after linear-time preprocessing (by a combinatorial algorithm) if and only if $(Q,\Delta)$ is FD-free-connex.
Note that this dichotomy has been proven in previous works for specific classes of queries and dependencies.
First, for queries without any FDs, it was shown in \cite{DBLP:phd/hal/BraultBaron13} that $(Q,\emptyset)$ is hard
when $Q$ is cyclic.
Then, in \cite{DBLP:conf/csl/BaganDG07}, it was shown that $(Q,\emptyset)$ is hard when $Q$ is acyclic but not free-connex.
More recently, in \cite{DBLP:journals/mst/CarmeliK20}, FDs were included, and it was shown that $(Q,\Delta)$ is hard when it is \textit{FD-acyclic} but not FD-free-connex, and when it is FD-cyclic and $\Delta$ is a set of \textit{simple} FDs.

The result in this section (the ``only if'' direction) is thus novel for the case where $(Q,\Delta)$ is FD-cyclic and $\Delta$ contains non-simple FDs. However, our proof technique naturally also works for the known cases.
We prove the following classifications (the classification restricted to claims (1)--(3) was first proven in \cite{DBLP:journals/mst/CarmeliK20}; Theorem~\ref{thm:main-fd} is a simplified version of Theorem~\ref{thm:dichotomy}).

\begin{restatable}{theorem}{thmdichotomy}
\label{thm:dichotomy}
    Let $Q$ be a query, $\Delta$ some FDs, and $D$ a database satisfying $\Delta$.
    The following implications hold:
    \begin{enumerate}
        \item If $(Q,\Delta)$ is FD-free-connex: $\sem{Q}$ can be enumerated with $O(1)$ delay after $O(|D|)$ preprocessing.
        \item If $(Q,\Delta)$ is FD-acyclic but not FD-free-connex: $\sem{Q}$ cannot be enumerated with $O(1)$ delay after $O(|D|)$ preprocessing assuming the \triangleConj.
        \item If $(Q,\Delta)$ is FD-cyclic and all $\delta\in \Delta$ are simple: $\sem{Q}$ cannot be enumerated with $O(1)$ delay after $O(|D|)$ preprocessing assuming the \triangleConj or the \klboolean for all $k>l> 2$.
        \item If $(Q,\Delta)$ is FD-cyclic and $Q^{\Delta}$ is full: $\sem{Q}$ cannot be enumerated with $O(1)$ delay after $O(|D|)$ preprocessing assuming the \kenum for all $k\geq 3$.
        \item If $(Q,\Delta)$ is FD-cyclic: $\sem{Q}$ cannot be enumerated by a combinatorial algorithm with $O(1)$ delay after $O(|D|)$ preprocessing assuming the \kcomb for all $k > 3$.
    \end{enumerate}
\end{restatable}

Note that Theorem~\ref{thm:dichotomy} leads to a complete linear-time dichotomy for combinatorial algorithms.
Moreover, claims (2)--(4) even rule out non-combinatorial algorithms; only claim (5) is restricted to combinatorial algorithms, as, non-combinatorially, $k$-cliques can be detected faster using fast matrix multiplication.
In particular, when $Q^{\Delta}$ (or $Q$) is full, the dichotomy holds \textit{non-combinatorially}.
In Section~\ref{sec:semiring}, we show that the dichotomy holds non-combinatorially for richer query semantics, e.g., when seeking minimal weight answers.

We prove Theorem~\ref{thm:dichotomy} by showing that if the query $(Q,\Delta)$ is FD-cyclic (resp. FD-free-connex), then there exists a non-pathological embedding.
Therefore, by Theorem~\ref{thm:lower}, no combinatorial algorithm is likely to only require linear-time preprocessing.
Concretely, we relate the structure of $(Q,\Delta)$ and the existence of \emph{non-pathological} embeddings as follows:

\begin{restatable}{proposition}{propexistEmb}
\label{prop:existEmb}
    Let $Q$ be a query and $\Delta$ a set of FDs. The following implications hold:
    \begin{enumerate}
        \item If $(Q,\Delta)$ is FD-acyclic but not FD-free-connex: An embedding $\phi\colon K_3\embs (Q,\Delta)$ exists.
        \item If $(Q,\Delta)$ is FD-cyclic and all $\delta\in \Delta$ are simple: An embedding $\phi\colon H_{k,k-1}\embs (Q,\Delta)$ exists.
        \item If $(Q,\Delta)$ is FD-cyclic: An embedding $\phi\colon K_{k}\embs (Q,\Delta)$ exists.
        \item If $(Q,\Delta)$ is FD-free-connex: Every FD-respecting embedding is pathological.
    \end{enumerate}
\end{restatable}

Claims 1--3 of Proposition~\ref{prop:existEmb} are proven constructively.
For this, we started with existing characterizations of acyclic (resp. free-connex) queries based on obstructions, i.e., the existence of specific sub-queries, established in~\cite{DBLP:phd/hal/BraultBaron13, DBLP:conf/csl/BaganDG07}.
These obstructions naturally lead to initial non-pathological $H_{k,k-1}$-embeddings which do \textit{not} respect the FDs.
However, by tracing back the FDs, these initial embedding can be extended to become FD-respecting embeddings.
For Claim (4), we show directly that any FD-respecting embedding into a FD-free-connex $(Q,\Delta)$ must be pathological.

Combining Proposition~\ref{prop:existEmb} with Theorem~\ref{thm:lower} and the linear-time preprocessing constant delay algorithm for free-connex queries immediately leads to Theorem~\ref{thm:dichotomy}.
Interestingly, Proposition~\ref{prop:existEmb} also leads to a novel characterization of acyclicity and free-connexity:

\begin{restatable}{corollary}{corcharacterization}
\label{cor:characterization}
    Let $Q$ be a query and $\Delta$ some FDs.
    Then, $(Q,\Delta)$ is \emph{not} FD-free-connex iff there exists an embedding $\phi\colon K_k\embs (Q,\Delta)$.
    Moreover, $Q$ is \emph{not} acyclic (resp. free-connex) iff there exists an embedding $\phi\colon K_k\embs (Q(),\emptyset)$ (resp. $\phi\colon K_k\embs (Q,\emptyset)$).

\end{restatable}

\section{Linear Time Dichotomy for Queries with Partition Constraints}
\label{sec:pc}

In the following, we aim to lift the techniques developed in the previous two sections to the recently introduced notion of queries with partition constraints (PCs)~\cite{DBLP:conf/icdt/DeedsM25}.
We show that for a query $Q$ and a set of PCs $\Gamma$, enumerating $\sem{Q}^D$ with constant delay after linear-time preprocessing is possible over databases such that $D\vDash \Gamma$ if and only if $(Q,\Gamma)$ is PC-free-connex (these notions are all formally defined later in this section).
First, we recall PCs.

\begin{definition}[\cite{DBLP:conf/icdt/DeedsM25}]
    For a relation $R(\X)$, a partition constraint is an expression of the form $\gamma=R\colon \cZ \xrightarrow{d}\Y$ (or simply $\cZ \xrightarrow{d}\Y$) where $d\geq 1, \Y\subseteq \X,$ and $\cZ\subseteq 2^{\Y}$ (i.e. a set of sets of variables).
    The relation $R$ satisfies $\gamma$, written $R\vDash \gamma$, when $R$ can be partitioned into $|\cZ|$ pieces $R=\bigcup_{\Z\in \cZ} R_{\Z}$ such that in every partition $R_{\Z}\subseteq \dom^{\X}$ and every $\z\in \dom^{\Z}$, we have:
    \begin{align}
        R_{\Z}[\Y\mid\z]:=|\{\x[\Y]\colon \x\in R_{\Z}, \x[\Z]=\z\}|\leq d \label{eq:leqd}
    \end{align}
    In words, every $\Z$-tuple has at most $d$ completions to a $\Y$-tuple in $R_{\Z}$.
    A partition constraint is called simple when $|\Z|=1$ for all $\Z\in \cZ$.
    A database $D$ satisfies a set of partition constraints $\Gamma$, written $D\vDash \Gamma$, when all relations $R$ in $D$ satisfy the constraints
    that mention them.
    An example of a partition constraint is provided in Appendix~\ref{app:sec5}.
\end{definition}
Notice that FDs are a special case of PCs where $d=1$ and $\mathcal{Z}=\{\Z\}$.
Further, note that we are interested in the data complexity of query-dependency pairs $(Q,\Gamma)$.
Thus, partition constraints are considered fixed, i.e, we see the $d$'s as being fixed constants.
Given this definition, we can naturally extend embeddings (Definition~\ref{def:emb}) to respect PCs. %
That is:

\begin{definition}
    Let $Q$ be a query and $\Gamma$ be a set of partition constraints for the relations in $Q$.
    Then, a function $\phi$ as in Definition~\ref{def:emb} is a (PC-respecting hyperclique) embedding into $(Q,\Gamma)$ when items (1) and (2) hold, and additionally
    \begin{itemize}
        \item[(3')] For every $\gamma=\cZ\xrightarrow{d}\Y\in \Gamma$, we have $\phi^{-1}(\Y)\subseteq \phi^{-1}(\Z_{\phi,\gamma})$ for some $\Z_{\phi,\gamma}\in \cZ$.
    \end{itemize}
    Analogous to before, we write $\phi\colon H_{k,l}\embs (Q,\Gamma)$ when $\phi$ is a non-pathological embedding.
\end{definition}

Naturally, if we have a PC-respecting embedding $\phi\colon H_{k,l}\embs(Q,\Gamma)$, then $\phi$ is also an FD-respecting embedding $\phi\colon H_{k,l}\embs(Q,\Delta_\phi)$ where $\Delta_\phi$ are the FDs
$\Delta_\phi:=\{\Z_{\phi,\gamma} \rightarrow \Y\mid \gamma=\cZ\xrightarrow{d}\Y\in \Gamma\}$ because items (3) and (3') coincide in that case.
Furthermore, a database $D$ satisfying $\Delta_\phi$ also satisfies $\Gamma$.
To verify this for each $\gamma=R\colon \mathcal{Z}\xrightarrow{d}\Y\in \Gamma$, we simply have to observe that $R_{\Z_{\phi,\gamma}}:=R$ satisfies Equation~\eqref{eq:leqd}.
Indeed, since an FD gives at most one completion, Equation~\eqref{eq:leqd}
holds for any $d\geq 1$.
Thus, the trivial partitioning $R=R_{\Z_{\phi,\gamma}} \cup \emptyset \dots \cup \emptyset$ witnesses $R\vDash \gamma$.
In particular, the database $D_{G}$ constructed in Definition~\ref{def:instance} satisfies $\Gamma$.
As a corollary we can prove Theorem~\ref{thm:lower} but for PCs instead of FDs.
\begin{restatable}{corollary}{corlowerPc}
\label{cor:lowerPc}
    Theorem~\ref{thm:lower} remains true when FDs are replaced by PCs.
\end{restatable}

Let us now use Corollary~\ref{cor:lowerPc} to prove the hardness of some example queries:

\begin{figure}
\begin{minipage}[b]{0.35\textwidth}
\begin{figure}[H]
\centering
\begin{tikzpicture}[scale = .8]

    \node (A) at (0,0) {
    \begin{tikzpicture}[scale = .25,font=\tiny]
        \node[inner sep=1pt] (A) at (90:2.5) {$c_1$};
        \node[inner sep=1pt] (B) at (-30:2.5) {$c_2$};
        \node[inner sep=1pt] (C) at (-150:2.5) {$c_3$};

        \draw (A) -- (B);
        \draw (B) -- (C);
        \draw (C) -- (A);
    \end{tikzpicture}
    };

    \node (A) at (2.5,0) {
    \begin{tikzpicture}[scale = .25,font=\tiny]
        \node[inner sep=1pt] (A) at (-45:2.5) {$c_3$};
        \node[inner sep=1pt] (B) at (45:2.5) {$c_2c_3$};
        \node[inner sep=1pt] (C) at (135:2.5) {$c_2$};
        \node[inner sep=1pt] (D) at (225:2.5) {$c_1$};

        \draw[double] (A) -- (B);
        \draw[double] (B) -- (C);
        \draw (C) -- (D);
        \draw (D) -- (A);
    \end{tikzpicture}
    };

    \node (A) at (0,-2) {
    \begin{tikzpicture}[scale = .25,font=\tiny]
        \node[inner sep=1pt] (A) at (-198:2.5) {$c_2c_3$};
        \node[inner sep=1pt] (B) at (-270:2.5) {$c_2$};
        \node[inner sep=1pt] (C) at (-342:2.5) {$c_1c_2$};
        \node[inner sep=1pt] (D) at (-54:2.5) {$c_1$};
        \node[inner sep=1pt] (E) at (-126:2.5) {$c_3$};

        \draw[double] (A) -- (B);
        \draw[double] (B) -- (C);
        \draw[double] (C) -- (D);
        \draw (D) -- (E);
        \draw[double] (E) -- (A);
    \end{tikzpicture}
    };

    \node (A) at (2.5,-2) {
    \begin{tikzpicture}[scale = .25,font=\tiny]
        \node[inner sep=1pt] (A) at (0:2.5) {$c_2c_3$};
        \node[inner sep=1pt] (B) at (-60:2.5) {$c_3$};
        \node[inner sep=1pt] (C) at (-120:2.5) {$c_1c_3$};
        \node[inner sep=1pt] (D) at (-180:2.5) {$c_1$};
        \node[inner sep=1pt] (E) at (-240:2.5) {$c_1c_2$};
        \node[inner sep=1pt] (F) at (60:2.5) {$c_2$};

        \draw[double] (A) -- (B);
        \draw[double] (B) -- (C);
        \draw[double] (C) -- (D);
        \draw[double] (D) -- (E);
        \draw[double] (E) -- (F);
        \draw[double] (F) -- (A);
    \end{tikzpicture}
    };

\end{tikzpicture}
    \caption{Hard Cycle Queries.}
    \label{fig:hard}

\end{figure}
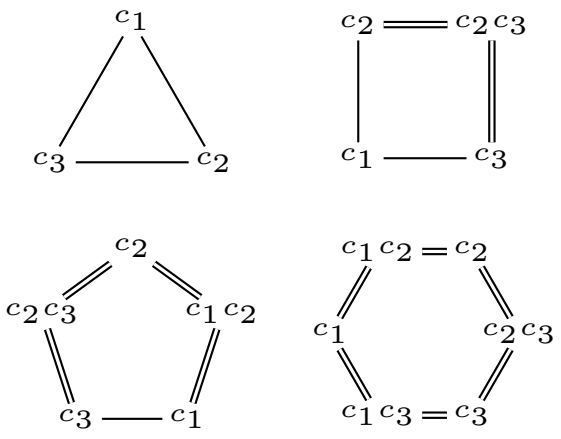
\end{minipage}
\hfill
\begin{minipage}[b]{0.63\textwidth}

\begin{figure}[H]
\centering
\begin{tikzpicture}[scale = .8]

    \node (A) at (-1.5,0) {
    \begin{tikzpicture}[scale = .25,font=\scriptsize]
        \node[circle, fill=black, inner sep=.9pt] (A) at (90:2.5) {};
        \node[circle, fill=black, inner sep=.9pt] (B) at (-30:2.5) {};
        \node[circle, fill=black, inner sep=.9pt] (C) at (-150:2.5) {};

        \draw[double] (A) -- (B);
        \draw (B) -- (C);
        \draw (C) -- (A);
    \end{tikzpicture}
    };

    \draw[->, >={Straight Barb}] (-.6,0) -- (0.1,0);

    \node (A') at (1,0) {
    \begin{tikzpicture}[scale = .25,font=\scriptsize]
        \node[circle, fill=black, inner sep=.9pt] (A) at (90:2.5) {};
        \node[circle, fill=black, inner sep=.9pt] (B) at (-30:2.5) {};
        \node[circle, fill=black, inner sep=.9pt] (C) at (-150:2.5) {};

        \draw[->, >={Straight Barb}] (A) -- (B);
        \draw (B) -- (C);
        \draw (C) -- (A);
    \end{tikzpicture}
    };

    \node (A) at (3,0) {
    \begin{tikzpicture}[scale = .25,font=\scriptsize]
        \node[circle, fill=black, inner sep=.9pt] (A) at (-45:2.5) {};
        \node[circle, fill=black, inner sep=.9pt] (B) at (45:2.5) {};
        \node[circle, fill=black, inner sep=.9pt] (C) at (135:2.5) {};
        \node[circle, fill=black, inner sep=.9pt] (D) at (225:2.5) {};

        \draw (A) -- (B);
        \draw[double] (B) -- (C);
        \draw (C) -- (D);
        \draw[double] (D) -- (A);
    \end{tikzpicture}
    };

    \draw[->, >={Straight Barb}] (3.9,0) -- (4.6,0);

    \node (A) at (5.5,0) {
    \begin{tikzpicture}[scale = .25,font=\scriptsize]
        \node[circle, fill=black, inner sep=.9pt] (A) at (-45:2.5) {};
        \node[circle, fill=black, inner sep=.9pt] (B) at (45:2.5) {};
        \node[circle, fill=black, inner sep=.9pt] (C) at (135:2.5) {};
        \node[circle, fill=black, inner sep=.9pt] (D) at (225:2.5) {};

        \draw (A) -- (B);
        \draw[->, >={Straight Barb}] (B) -- (C);
        \draw (C) -- (D);
        \draw[->, >={Straight Barb}] (D) -- (A);
    \end{tikzpicture}
    };

    \node (A') at (7.0,0) {
    \begin{tikzpicture}[scale = .25,font=\scriptsize]
        \node[circle, fill=black, inner sep=.9pt] (A) at (-45:2.5) {};
        \node[circle, fill=black, inner sep=.9pt] (B) at (45:2.5) {};
        \node[circle, fill=black, inner sep=.9pt] (C) at (135:2.5) {};
        \node[circle, fill=black, inner sep=.9pt] (D) at (225:2.5) {};

        \draw (A) -- (B);
        \draw[->, >={Straight Barb}] (B) -- (C);
        \draw (C) -- (D);
        \draw[<-, >={Straight Barb}] (D) -- (A);
    \end{tikzpicture}
    };

    \node (A) at (-1.5,-2) {
    \begin{tikzpicture}[scale = .25,font=\scriptsize]
        \node[circle, fill=black, inner sep=.9pt] (A) at (-198:2.5) {};
        \node[circle, fill=black, inner sep=.9pt] (B) at (-270:2.5) {};
        \node[circle, fill=black, inner sep=.9pt] (C) at (-342:2.5) {};
        \node[circle, fill=black, inner sep=.9pt] (D) at (-54:2.5) {};
        \node[circle, fill=black, inner sep=.9pt] (E) at (-126:2.5) {};

        \draw[double] (A) -- (B);
        \draw[double] (B) -- (C);
        \draw[double] (C) -- (D);
        \draw[double] (D) -- (E);
        \draw[double] (E) -- (A);
    \end{tikzpicture}
    };

    \draw[->, >={Straight Barb}] (-.6,-2) -- (0.1,-2);

    \node (A) at (1,-2) {
    \begin{tikzpicture}[scale = .25,font=\scriptsize]
        \node[circle, fill=black, inner sep=.9pt] (A) at (-198:2.5) {};
        \node[circle, fill=black, inner sep=.9pt] (B) at (-270:2.5) {};
        \node[circle, fill=black, inner sep=.9pt] (C) at (-342:2.5) {};
        \node[circle, fill=black, inner sep=.9pt] (D) at (-54:2.5) {};
        \node[circle, fill=black, inner sep=.9pt] (E) at (-126:2.5) {};

        \draw[<-, >={Straight Barb}] (A) -- (B);
        \draw[->, >={Straight Barb}] (B) -- (C);
        \draw[->, >={Straight Barb}] (C) -- (D);
        \draw[<-, >={Straight Barb}] (D) -- (E);
        \draw[->, >={Straight Barb}] (E) -- (A);
    \end{tikzpicture}
    };

    \node (A) at (2.8,-2) {
    \begin{tikzpicture}[scale = .25,font=\scriptsize]
        \node[circle, fill=black, inner sep=.9pt] (A) at (-198:2.5) {};
        \node[circle, fill=black, inner sep=.9pt] (B) at (-270:2.5) {};
        \node[circle, fill=black, inner sep=.9pt] (C) at (-342:2.5) {};
        \node[circle, fill=black, inner sep=.9pt] (D) at (-54:2.5) {};
        \node[circle, fill=black, inner sep=.9pt] (E) at (-126:2.5) {};

        \draw[<-, >={Straight Barb}] (A) -- (B);
        \draw[->, >={Straight Barb}] (B) -- (C);
        \draw[->, >={Straight Barb}] (C) -- (D);
        \draw[->, >={Straight Barb}] (D) -- (E);
        \draw[<-, >={Straight Barb}] (E) -- (A);
    \end{tikzpicture}
    };

    \node (A) at (4.6,-2) {
    \begin{tikzpicture}[scale = .25,font=\scriptsize]
        \node[circle, fill=black, inner sep=.9pt] (A) at (-198:2.5) {};
        \node[circle, fill=black, inner sep=.9pt] (B) at (-270:2.5) {};
        \node[circle, fill=black, inner sep=.9pt] (C) at (-342:2.5) {};
        \node[circle, fill=black, inner sep=.9pt] (D) at (-54:2.5) {};
        \node[circle, fill=black, inner sep=.9pt] (E) at (-126:2.5) {};

        \draw[<-, >={Straight Barb}] (A) -- (B);
        \draw[->, >={Straight Barb}] (B) -- (C);
        \draw[->, >={Straight Barb}] (C) -- (D);
        \draw[->, >={Straight Barb}] (D) -- (E);
        \draw[->, >={Straight Barb}] (E) -- (A);
    \end{tikzpicture}
    };

    \node (A) at (6.4,-2) {
    \begin{tikzpicture}[scale = .25,font=\scriptsize]
        \node[circle, fill=black, inner sep=.9pt] (A) at (-198:2.5) {};
        \node[circle, fill=black, inner sep=.9pt] (B) at (-270:2.5) {};
        \node[circle, fill=black, inner sep=.9pt] (C) at (-342:2.5) {};
        \node[circle, fill=black, inner sep=.9pt] (D) at (-54:2.5) {};
        \node[circle, fill=black, inner sep=.9pt] (E) at (-126:2.5) {};

        \draw[->, >={Straight Barb}] (A) -- (B);
        \draw[->, >={Straight Barb}] (B) -- (C);
        \draw[->, >={Straight Barb}] (C) -- (D);
        \draw[->, >={Straight Barb}] (D) -- (E);
        \draw[->, >={Straight Barb}] (E) -- (A);
    \end{tikzpicture}
    };

\end{tikzpicture}
    \caption{Easy Cycle Queries.}
    \label{fig:easy}

\end{figure}
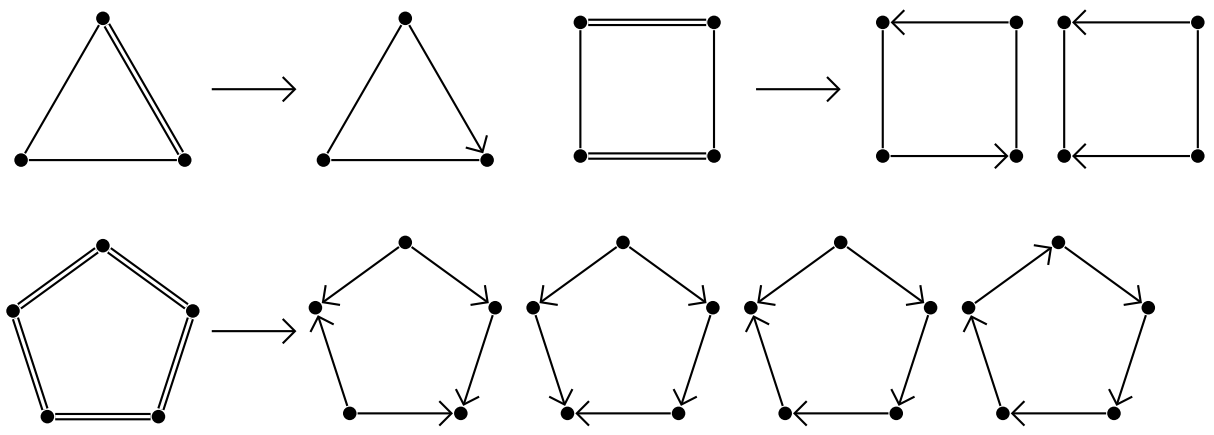
\end{minipage}
\end{figure}

\begin{example} \label{ex:hardCycle}
Consider the $k$-cycle query
$C_k()\leftarrow R_1(X_1,X_2), \dots, R_k(X_k,X_{k+1})$
(we take the indices modulo $k$)
together with some PCs
$\Gamma_I:=\{R_i\colon\{X_i,X_{i+1}\}\xrightarrow{d}X_iX_{i+1}\mid i\in I\}$
for some subset $I\subseteq [k]$.
For example, consider the specific combination $(C_4,\Gamma_{\{1,2\}})$.
We observe that there exists an PC-respecting embedding $\phi\colon K_3\embs (C_4,\Gamma_{\{1,2\}})$, depicted in the top right of Figure~\ref{fig:hard}.
Double lines denote partition constraint relations and single lines denote unconstrained relations. Note that the embedding respects the two partition constraints as the top right variable contains a superset of the clique nodes of its neighbors, i.e., $\{c_2,c_3\}\supseteq \{c_2\}, \{c_2,c_3\}\supseteq \{c_3\}$.
Consequently, $(C_4,\Gamma_{\{1,2\}})$ probably requires more than linear-time preprocessing due to Corollary~\ref{cor:lowerPc}.
In fact, the other 3 PC-respecting $K_3$-embeddings depicted in Figure~\ref{fig:hard} show that $(C_3,\emptyset), (C_5,\Gamma_{[4]}), $ and  $(C_6,\Gamma_{[6]})$ probably also require more than linear-time preprocessing.
Moreover, as the 6-cycle query is hard even when all relations are constrained, all $(C_k,\Gamma_{I})$ are hard for $k\geq 6$, no matter the $I\subseteq [k]$.
We will continue this example later, showing that these are precisely the hard cycle queries.
\end{example}

In general, a $\phi\colon H_{k,l}\embs(Q,\Delta_\phi)$ as above ensures that $(Q,\Delta_{\phi})$ is not FD-free-connex and gives us a superlinear lower bound.
Conversely, if we can produce a non-FD-free-connex query $(Q,\Delta_\Gamma)$ by choosing a single $\Z_{\gamma}\in \cZ$ for each $\gamma=\cZ\xrightarrow{d}\Y\in \Gamma$, then we can find an
FD-respecting
embedding $\phi\colon H_{k,l}\embs (Q,\Delta_\Gamma)$ by Proposition~\ref{prop:existEmb}. Clearly, $\phi$ is then also a PC-respecting embedding $\phi\colon H_{k,l}\embs (Q,\Gamma)$. This suggests that we may be able to characterize the queries $(Q,\Gamma)$ that admit a constant delay linear-time preprocessing algorithm by examining $(Q,\Delta_\Gamma)$ for all possible choices of $\Delta_\Gamma$.
In that light, we define PC-acyclicity and PC-free-connexity of $(Q,\Gamma)$:
\begin{definition} \label{def:pc-free-connex}
    Let $Q$ be a query and $\Gamma$ be set of partition constraints.
    We call $(Q,\Gamma)$ PC-acyclic (resp. PC-free-connex) when $(Q,\Delta_\Gamma)$ is FD-acyclic (resp. FD-free-connex) for all choices of $\Z_{\gamma}\in \cZ$ for $\gamma=\cZ\xrightarrow{d}\Y\in \Gamma$ and $\Delta_\Gamma:=\{R\colon\Z_{\gamma}\rightarrow \Y\mid \gamma=R\colon\cZ\xrightarrow{d}\Y\in \Gamma\}.$
\end{definition}

We prove the following analog to Theorem~\ref{thm:dichotomy} for PCs.

\begin{restatable}{theorem}{cordichotomyPc}
\label{thm:dichotomyPc}
    Theorem~\ref{thm:dichotomy} remains true when FDs are replaced by PCs.
\end{restatable}

Thus, Theorem~\ref{thm:dichotomyPc} established the dichotomy for PCs where PC-free-connexity is the deciding criterion. From this, Theorem~\ref{thm:main-pc} follows.

\begin{example}
We continue Example~\ref{ex:hardCycle}, looking for cyclic queries--PCs combinations that only require linear-time preprocessing.
Put differently, we look for PC-free-connex combinations.
Consider Figure~\ref{fig:easy}.
On the left of the arrows, three combinations $(C_k,\Gamma_{I})$ are depicted and, on the right, all non-isomorphic $(C_k,\Delta_{\Gamma})$ that have to be considered are depicted (an edge $X\rightarrow Y$ means $X\rightarrow Y\in \Delta_{\Gamma}$ as an FD).
All of these are FD-acyclic and, since the queries are Boolean, also
FD-free-connex.
Hence, the depicted $(C_k,\Gamma_{I})$ are PC-free-connex (and PC-acyclic), and therefore only require linear-time preprocessing.

Combining with the result of Example~\ref{ex:hardCycle}, one can easily check that (up to isomorphism), any $(C_k,\Gamma_I)$ is either hard because $k> 6$, hard because $(C_k,\Gamma_{I'})$ is depicted in Figure~\ref{fig:hard} for some $I\subseteq I'$, or easy as $(C_k,\Gamma_{I''})$ is depicted in Figure~\ref{fig:easy} for some $I''\subseteq I$.
\end{example}

We now explain the parts needed to prove Theorem~\ref{thm:dichotomyPc}.
First, notice that we can simply extend Proposition~\ref{prop:existEmb} and Corollary~\ref{cor:characterization} from FDs to PCs.

\begin{restatable}{corollary}{corexistEmbPc}
\label{cor:existEmbPc}
    Proposition~\ref{prop:existEmb} and Corollary~\ref{cor:characterization} remain true when FDs are replaced by PCs.
\end{restatable}

Then, the last ingredient missing to prove Theorem~\ref{thm:dichotomyPc} is the existence of a linear-time constant delay algorithm when $(Q,\Gamma)$ is PC-free-connex.
We sketch this next.

\begin{restatable}{theorem}{thmpcLinear}
\label{thm:pcLinear}
    Let $Q$ be a query and $\Gamma$ some PCs s.t.\ $(Q,\Gamma)$ is PC-free-connex.
    Then, over databases $D\vDash \Gamma$, the answers $\sem{Q}$ can be enumerated  with $O(1)$ delay after $O(|D|)$ preprocessing. (Recall, we consider the values $d$ of the PCs to be a fixed constant) %
\end{restatable}

\begin{proof}[Proof Sketch.]
    The upper bound follows by applying the linear-time constant-factor partitioning algorithm for PCs~\cite{DBLP:conf/icdt/DeedsM25}.
    This produces a constant number of subdatabases, each satisfying an appropriate set of (relaxed) FDs.
    Since every resulting query is FD-free-connex, we enumerate each slice using the standard FD-free-connex algorithm and remove duplicate outputs using the Cheater’s Lemma~\cite{DBLP:journals/tods/CarmeliK21}.
\end{proof}

\section{Extension to Sum-Product Queries}
\label{sec:semiring}

In this final technical section, we lift our results from conjunctive queries to \emph{sum-product queries} over commutative semirings~\cite{DBLP:conf/pods/KhamisNR16, DBLP:conf/pods/GreenKT07, DBLP:conf/icalp/FanKZ23}.
This generalization captures, among other tasks, counting the answers to a conjunctive query, finding minimal weight answers, and computing the provenance of answers.
Beyond the added generality, this setting also allows us to address the main caveat of our dichotomy: Claim 5 of Theorem~\ref{thm:dichotomy} is restricted to combinatorial algorithms, as the \kcomb fails when arbitrary algorithms are allowed.
As we will see, the natural semiring analogue of the \kcomb is believed to hold for \emph{arbitrary} algorithms over important semirings such as the tropical semiring.
Thereby, e.g.\ for minimal weight queries, the linear-time dichotomy holds irrespective of the class of algorithms.

\textbf{Sum-Product Queries.}
A \emph{(commutative) semiring} is a tuple $\mathbb{S}=(S,\oplus,\otimes,0,1)$ such that $(S,\oplus,0)$ and $(S,\otimes,1)$ are commutative monoids, $\otimes$ distributes over $\oplus$, and $0$ is absorbing for $\otimes$.
An \emph{$\mathbb{S}$-relation} is a relation $R\subseteq\dom^k$ together with a function that annotates every tuple $\boldsymbol{x}\in R$ by a semiring value.
With some abuse of notation, we use $R_i$ both for a relation in a database $D$ and for its annotation function; thus, $R_i(\boldsymbol{x})\in S$ denotes the annotation of a tuple $\boldsymbol{x}\in R_i$.
An \emph{$\mathbb{S}$-database} is a collection $D=(R_1,\dots,R_m)$ of $\mathbb{S}$-relations.

Over an $\mathbb{S}$-database $D$, we may evaluate a query $Q(\X_0)\leftarrow R_1(\X_1),\dots,R_r(\X_r)$ as a \emph{sum-product query} (SPQ).
In that case, additionally to evaluating $Q$ traditionally, we compute the annotations for every $\x\in \sem{Q}$.
The annotations $\sem{Q}(\x)\in S$ are defined as follows:
\[
\sem{Q}(\x):= \bigoplus_{\boldsymbol{y}\in \sem{Q(\var(Q))}\colon \boldsymbol{y}[\X_0]=\x} \bigotimes_{i=1,\dots,r} R_i(\boldsymbol{y}[\boldsymbol{X}_i])
\]
In this expression, $\sem{Q(\var(Q))}$ refers to the answers of the full version of $Q$.
Intuitively, when evaluated as an SPQ, projection is replaced by $\oplus$-aggregation.

\textbf{Semiring Conjecture.}
We extend the \kcomb of Section~\ref{sec:prelims} to graphs with semiring edge weights.
An $\S$-weighted host graph $G=(V,E,w)$ is a graph together with edge weights $w\colon E\rightarrow \S$. The weight of a clique $K\in K_{k}(G)$ is $w(K):=\bigotimes_{e\in\binom{K}{2}}w(e)$.
We use the following conjecture parameterized by $\S,k$ where $n:=|V|$:
\begin{itemize}
    \item \ksring: Given an $\S$-weighted graph $G=(V,E,w)$, the total weight of all $k$-cliques, $\bigoplus_{K\in K_k(G)}w(K)$, cannot be computed in time $O(n^{k-\epsilon})$ for any $\epsilon> 0$.
\end{itemize}
It is important to note that we view the empty sum to be undefined rather than $0\in S$.
Further, in the computational model for this conjecture -- and evaluating SPQs in general -- we assume that each RAM cell can hold a single semiring element and semiring arithmetic only requires constant time.

Over the trivial semiring $\top$ with only a single element, computing this sum is equivalent to deciding whether $G$ contains a $k$-clique.
Thus, the \ksring is known to \emph{fail} for standard semirings like $\top$ and the counting semiring $\mathbb{N}$ when allowing non-combinatorial algorithms, as $k$-cliques can be detected and counted using fast matrix multiplication~\cite{nevsetvril1985complexity}.
Restricted to combinatorial algorithms, the \ktrivial is exactly the \kcomb.
In contrast, over the tropical semiring, $\bigoplus_{K\in K_k(G)}w(K)$ is the weight of a minimal weight $k$-clique, and the \ktrop {} -- i.e., the \minweightkclique\ -- is believed to hold for \emph{arbitrary} algorithms, as established in \cite{DBLP:conf/icalp/AbboudWW14}.

\textbf{Lifting the Results.}
All results of Sections~\ref{sec:emb}--\ref{sec:pc} generalize to SPQ.
For the lower bounds, the canonical database $D_G$ of Definition~\ref{def:instance} is annotated using the edge weights of $G$: each tuple is annotated by the product of the weights of the edges that its relation covers (see the appendix for the formal definition).
In fact, the proofs in the appendix are given directly in this generality.
Importantly, in Theorem~\ref{thm:lower}, we can then replace the \kcomb with the \ksring conjecture in Claim 3 and do not have to restrict to combinatorial algorithm.
This remains true when going to PCs.

Thus, since an embedding $\phi\colon K_k\embs (Q,\Gamma)$ exists if and only if $(Q,\Gamma)$ is not PC-free-connex, we can state the following concise dichotomy theorem for semirings $\S$:
\begin{restatable}{theorem}{semiring}
\label{thm:semiring}
    Assume the \ksring and the \kenum for all $k$.
    Let $Q$ be a query, $\Gamma$ be a set of PCs, and $D$ an $\S$-database satisfying $\Gamma$.
    Evaluating $Q$ as a SPQ over $D$ can be done with $O(1)$ delay after $O(|D|)$ preprocessing iff $(Q,\Gamma)$ is PC-free-connex.
\end{restatable}

In particular, instantiating Theorem~\ref{thm:semiring} with $\S=\mathbb{T}$ already yields a complete linear-time dichotomy for minimal weight query evaluation with FDs or PCs that holds for \emph{arbitrary} algorithms (i.e., Theorem~\ref{thm:main-sr}), and instantiating it with $\S=\mathbb{N}$ yields the analogous dichotomy for counting the answers to conjunctive queries when restricting to combinatorial algorithms.

\section{Conclusion}
\label{sec:conclusion}

We characterized conjunctive queries and sum-product queries whose answers can be enumerated with constant delay after linear-time preprocessing by (combinatorial) algorithms for databases with functional dependencies (FDs) or partition constraints (PCs).
We introduced FD-respecting hyperclique embeddings, which helped us derive conditional super-linear fine-grained lower bounds for every query-FD pair that is not FD-free-connex.
This approach extended to PCs, leading to the PC-dichotomy.

Our work opens several directions for future work.
One pressing question is whether one can derive general lower bounds for arbitrary (non-combinatorial) algorithms.
For that case, we only established the dichotomy non-combinatorially for full queries and for specific semirings.
Another direction is to go beyond the linear-time regime.
In that vein, Bringmann $\&$ Gorbachev~\cite{DBLP:conf/stoc/BringmannG25} recently used clique embeddings to provide matching lower and upper bounds for all binary full/Boolean queries solvable with only sub-quadratic preprocessing.
This raises the question of whether FD-respecting embeddings are sufficient to derive lower bounds for all sub-quadratic binary queries with FDs or PCs.
Beyond data complexity, it is well-known that checking whether a query is acyclic or free-connex can be done in linear time.
However, for queries $(Q,\Gamma)$ with PCs, we do not know of any polynomial-time algorithm for determining if $(Q,\Gamma)$ is PC-free-connex.

\appendix
\allowdisplaybreaks

\section{Appendix for Section~\ref{sec:emb}}

Throughout the appendix, we make, w.l.o.g., a couple of simplifying assumptions to the problems used by our fine-grained complexity assumption.
That is, when we are interested in $(k,l)$-hypercliques in host hypergraph $G=(V,E)$, we assume that $G$ is $k$-partite and $V=V_1\cup\dots \cup V_k$, $G$ is $l$-uniform, and all $(k,l)$-hypercliques in $G$ use one vertex from each partition.
This is justifies as we can always transform $G$ into this form.
First, to make $G$ uniform, we simply drop all edges which do not precisely contain $l$ vertices.
Second, pick an arbitrary linear order $\preceq$ on $V$ and then create $k$ copies $v_1,\dots, v_k$ of each $v\in V$ which serve as the vertices of a new host hypergraph $G'$.
I.e., the vertices of $G'$ are $V_1=\{v_1\mid v\in V\},\dots, V_k=\{v_k\mid v\in V\}$.
Edges $e=\{u,v,w,\dots\}$ from $G$ are then inserted into $G'$ such that they are consistent with $\preceq$.
That is, say $u\prec v \prec w\prec \cdots$, then $\{u_i,v_j,w_t,\dots\}$ is added to $G'$ for $i< j< t<\cdots$.
Thus, every $(k,l)$-hypercliques $u^1\prec \dots \prec u^k$ in $G$ uniquely corresponds to the $(k,l)$-hyperclique $u^1_1\prec \dots \prec u^k_k$ in $G'$.
All of this only requires linear-time processing (we treat $k,l$ as constants), so these assumptions are justified w.l.o.g.

When we are dealing with a $k$-partite hypergraph on vertices $V=V_1\cup\dots \cup V_k$ and we have a $e\subseteq [k]$, we write $V^e$ to denote tuples $\bv\in V^e$ such that $\bv[c]\in V_c$ for $c\in e$.

Furthermore, throughout the appendix, we work in the general setting of sum-product queries over an arbitrary commutative semiring $\S$ (see Section~\ref{sec:semiring}); the statements in the main body correspond to the special case of conjunctive queries, i.e., of the trivial semiring $\S=\top$ with a single element.
In this general setting, the canonical database $D_G$ of Definition~\ref{def:instance} is constructed from an $\S$-weighted host hypergraph $G=(V,E,w)$ and the annotations of a $\x_i=(\bv_i[\phi^{-1}(X)])_{X\in \X_i}\in R_i$ is
$$R_i(\x_i):=\bigotimes_{R_i \text{ covers } e \in \binom{[k]}{l}}w(\bv_i[e]).$$

Before proving Theorem~\ref{thm:lower}, we prove a Lemma that connects the answers of a query $Q$ evaluated over the canonical instance $D_G$ to the hypercliques in $G$.

\begin{restatable}{lemma}{lemdatabase}
\label{lem:database}
    Let $\phi\colon H_{k,l}\embs (Q,\Delta)$ be a FD-respecting hyperclique embedding and $G=(V,E,w)$ an $l$-uniform $\S$-weighted hypergraph.
    Then, $D_G\vDash \Delta$ can be constructed in $O(n^{\wed(\phi)})$ time and
    the following mapping from partial hypercliques to $\sem{Q(\var(Q))}^{D_G}$ is a bijection:
    \begin{align*}
        f\colon \left\{\bv\in V^{[k]}\,\middle|\, \forall e\in \binom{[k]}{l} \text{ that is covered by a } R_i\colon \bv[e]\in E\right\} &\rightarrow \sem{Q(\var(Q))}^{D_G},\\
        \bv&\mapsto (\bv[\phi^{-1}(X)])_{X\in \var(Q)}
    \end{align*}
    Further, the annotations of $\bm x=(\bv[\phi^{-1}(X)])_{X\in \var(Q)} \in \dom^{\var(Q)}$ in $\sem{Q(\var(Q))}$ are
    $$\sem{Q(\var(Q))}^{D_G}(\bm x)=\bigotimes_{R_i \text{ covers } e\in \binom{[k]}{l}} w(\bv[e]) .$$
    Lastly, the summed weight of all hypercliques in $G$ can be computed directly from $\sem{Q(\X_0)}^{D_G}$ as
    \begin{align}
    \bigoplus_{\bv\in H_{k,l}(G)}w(\bv)=\bigoplus_{\substack{\bv_0\in V^{\phi^{-1}(\X_0)}\colon \\ \forall e \text{ covered by } Q\colon \bv_0[e]\in E\\ ((\bv_0[\phi^{-1}(X)])_{X\in \X_0})\in \sem{Q(\X_0)}^{D_G}}}&\sem{Q(\X_0)}^{D_G}((\bv_0[\phi^{-1}(X)])_{X\in \X_0})  \label{eq:lem:sum}\\
    &\otimes \bigotimes_{Q \text{ covers } e\in \binom{[k]}{l}} w(\bv_0[e]). \nonumber
    \end{align}
\end{restatable}

\begin{proof}
Recall that the relations $R_i$ in $D_G$ are
\[
    R_i:=\left\{
    (\bv_i[\phi^{-1}(X)])_{X\in \X_i}
    \,\middle|\,
    \begin{array}{r}
    \bv_i\in V^{\phi^{-1}(\X_i)} \text{ such that }
    \bv_i[c]\in V_c \text{ for all } c\in \phi^{-1}(\X_i),\\
    \text{ and } \bv_i[e]\in E \text{ for all } e\in \binom{[k]}{l}
    \text{ covered by } R_i
    \end{array}
    \right\}.
    \]
Thus, first of all, the naive construction of $D_G$ only takes $O(n^{\wed(\phi)})$.
Further, let us consider a $R_i\colon\Z\rightarrow \Y\in \Delta$ and two tuples $(\bv_i[\phi^{-1}(X)])_{X\in \X_i}, (\bv'_i[\phi^{-1}(X)])_{X\in \X_i}\in R_i$ such that $(\bv_i[\phi^{-1}(X)])_{X\in \Z}=(\bv'_i[\phi^{-1}(X)])_{X\in \Z}$.
Then, in particular for any $c\in \phi^{-1}(\Z)$ we have
$$\bv_i[c]=(\bv_i[\phi^{-1}(\Z)])[c]=(\bv'_i[\phi^{-1}(\Z)])[c]=\bv'_i[c].$$
As $\phi\colon H_{k,l}\embs (Q,\Delta)$, we have $\phi^{-1}(\Z)\supseteq \phi^{-1}(\Y)$.
Thus, furthermore,
$$(\bv_i[\phi^{-1}(X)])_{X\in \Y}=(\bv'_i[\phi^{-1}(X)])_{X\in \Y}$$
and $R_i\vDash \Z\rightarrow \Y$.
As the dependency was chosen arbitrarily, $D_G\vDash \Delta$.

Next, we prove the content of the relation $\sem{Q(\var(Q))}^{D_G}$.
First, let us pick a $\bv\in V^{[k]}$ such that $\bv[e]\in E$ for every $e$ that is covered by a $R_i$.
Then, $(\bv[\phi^{-1}(X)])_{X\in \bm X_i}\in R_i$ for all $i$ and, consequently, $(\bv[\phi^{-1}(X)])_{X\in \var(Q)}\in\sem{Q(\var(Q))}$.
Conversely, we have to show that all tuples $\boldsymbol{t}\in \sem{Q(\var(Q))}$ are of that form.
To that end, let us pick an arbitrary tuple of $R_i$ which is of the form $(\bv_i[\phi^{-1}(X)])_{X\in \X_i}=\boldsymbol{t}[\X_i]$.
I.e., we get some $\bv_1\in V^{\phi^{-1}(\X_1)}, \bv_2\in V^{\phi^{-1}(\X_2)}, \dots$.
We have to show that the $\bv_i$ are consistent and uniquely defines a $\bv\in V^{[k]}$ such that $\bv_i=\bv[\phi^{-1}(\X_i)]$ for each $i\geq 1$ and $\boldsymbol{t}[X]=\bv[\phi^{-1}(X)]$.
To that end, pick $c\in[k]$ arbitrarily.
First of all, the different tuples have to agree on each position $X\in \var(Q)$ to be in $\sem{Q(\var(Q))}$.
Thus,
$$\bv_i[\phi^{-1}(X)]=\bv_{i'}[\phi^{-1}(X)]=\boldsymbol{t}[X]$$
for $X\in \X_i\cap\X_{i'}$.
Then, for two $X,X'\in \X_i$ that share a $c\in \phi^{-1}(X)\cap \phi^{-1}(X')$ we have
$$(\boldsymbol{t}[X])[c]=\bv_i[c]=(\boldsymbol{t}[X'])[c].$$
Then, as $\phi\colon H_{k,l}\embs (Q,\Delta)$, we have that the hypergraph $H_{\phi(c)}=(\phi(c), \{\X_i\cap \phi(c)\mid i\geq 1\})$ is connected.
That is, for any two $X,X'\in \var(Q)$ with $c\in \phi^{-1}(X)\cap \phi^{-1}(X')$, there is a path $X=X_1,\dots, X_{s+1}=X'$ in $H_{\phi(c)}$ using the edges $\X_{i_j}\cap \phi(c), j=1,\dots,s$ .
Thus,
$$(\boldsymbol{t}[X])[c]=\bv_{i_1}[c]=\dots = \bv_{i_s}[c] =(\boldsymbol{t}[X'])[c].$$
Consequently, $\boldsymbol{t}_c:=(t[X])[c]\in V$ is well-defined and does not depend on the pick $X\in \phi(c)$.
Further, we can now define $\bv\in V^{[k]},\bv[c]:=\boldsymbol{t}_{c}$ and $\boldsymbol{t}=(\bv[\phi^{-1}(X)])_{X\in\var(Q)}$ is as sought after.
Hence, $\sem{Q(\var(Q))}$ is as claimed and, moreover, $f$ is a bijection.

Now let us compute:
\begin{align*}
    \sem{Q(\var(Q))}((\bv[\phi^{-1}(X)])_{X\in \var(Q)})&=\bigotimes_{R_i}R_i((\bv[\phi^{-1}(X)])_{X\in \X_i}) \\
    &=\bigotimes_{R_i}\bigotimes_{e\colon R_i \text{ covers } e\in \binom{[k]}{l}} w(\bv[e]) \\
    &= \bigotimes_{i,e\colon R_i \text{ covers } e\in \binom{[k]}{l}}w(\bv[e]).
\end{align*}
as every $e\in \binom{[k]}{l}$ is covered by at most one $R_i$.

Finally, let us compute
{\small
\begin{align*}
    &\bigoplus_{\bv\in H_{k,l}(G)}w(\bv)\\
    & = \bigoplus_{\substack{\bv\in V^{[k]}\\ \forall e\in \binom{[k]}{l}\colon \bv[e]\in E}}\bigotimes_{e\in \binom{[k]}{l}} w(\bv[e])\\
    & = \bigoplus_{\substack{\bv\in V^{[k]}\\ \forall e\in \binom{[k]}{l}\colon \bv[e]\in E}}\bigotimes_{R_i \text{ covers }e\in \binom{[k]}{l}} w(\bv[e]) \otimes \bigotimes_{Q \text{ covers }e\in \binom{[k]}{l}} w(\bv[e])\\
    & = \bigoplus_{\substack{\bv\in V^{[k]}\\ \forall e\in \binom{[k]}{l}\colon \bv[e]\in E}} \sem{Q(\var(Q))}((\bv[\phi^{-1}(X)])_{X\in\var(Q)}) \otimes \bigotimes_{Q \text{ covers }e\in \binom{[k]}{l}} w(\bv[e])\\
    & = \bigoplus_{\substack{\bv_0\in V^{\phi^{-1}(\X_0)}\\\forall e \text{ cov. by } Q\colon \bv_0[e]\in E}} \bigoplus_{\substack{\bv_b\in V^{[k]\setminus \phi^{-1}(\X_0)}\\ \forall e \text{ cov. by } R_i\colon (\bv_0,\bv_b)[e]\in E}}\sem{Q(\var(Q))}(((\bv_0,\bv_b)[\phi^{-1}(X)])_{X\in\var(Q)}) \\
    & \quad \quad \quad \quad \otimes \bigotimes_{Q \text{ covers }e\in \binom{[k]}{l}} w(\bv_0[e])\\
    &=\bigoplus_{\substack{\bv_0\in V^{\phi^{-1}(\X_0)}\\ \forall e \text{ cov. by } Q\colon \bv_0[e]\in E \\ ((\bv_0[\phi^{-1}(X)])_{X\in \X_0}) \in \sem{Q}(\X_0)}} \sem{Q(\X_0)}((\bv_0[\phi^{-1}(X)])_{X\in \X_0})\otimes \bigotimes_{Q \text{ covers } e\in \binom{[k]}{l}} w(\bv_0[e]).
\end{align*}
}

In the last step we simply apply distributivity and aggregate the tuples that only differ on bound variables, i.e., that agree on the part $\bv_0\in V^{\phi^{-1}(\X_0)}$ but not on $\bv_b\in V^{[k]\setminus \phi^{-1}(\X_0)}$.
There, we use both the structure of $\sem{Q(\var(Q))}$ we verified before and the bijection $f$.
\end{proof}

With this lemma, we can prove Theorem~\ref{thm:lower}.

\thmlower*

\begin{proof}

    For each part, we show a reduction from the problem in the conjecture to the problem of enumerating $Q$.
    For all claims, we begin by constructing the database $D_G$ where $D_G\vDash \Delta$.
    We use Lemma~\ref{lem:database}, simply restricted to the trivial single element semiring $\S=\top$.
    Due to Lemma~\ref{lem:database}, this construction takes $O(n^{wed(\phi)})$ time, and we are guaranteed that $|D_G|=O(n^{\wed(\phi)})$.
    We now proceed by claim.

    \textbf{Claim (1):} Given a triangle embedding $\phi\colon K_3\embs (Q,\Delta)$, we know $wed(\phi)=2$ as $\phi$ would otherwise be pathological, so the canonical database is of size $|D_G|=O(n^2)$. Assuming the statement does not hold, we have access to an oracle for enumerating $\sem{Q}$ with constant delay after $O(|D_G|^{1+o(1)})=O(n^{2+o(1)})$ time preprocessing. When the triangle's edges are  covered only by body atoms, then we can stop when the first answer to $Q$ is output.
    This is because then there must be a $\boldsymbol{t}\in \sem{Q(\var(Q))}$.
    By applying Lemma~\ref{lem:database}, we get a $\bv:=f^{-1}(\boldsymbol{t})\in V^{[3]}$ such that $w(\bv)\neq 0$.
    Thus, in particular $\bv[1,2], \bv[2,3], \bv[1,3]\in E(G)$, i.e., $\bv$ forms a triangle in $G$.
    As $f$ is a bijection, this logic also works in the other direction and a triangle formed by $\bv$ implies the existence of a $\boldsymbol{t}\in \sem{Q(\var(Q))}$ which is not lost when going to the non-full query $Q$.

    When the head $Q$ is used to cover an edge of the triangle then we know that $\phi^{-1}(\X_0)\subsetneq [3]$ as otherwise it would be a pathological embedding.
    W.l.o.g., $\phi^{-1}(\X_0)=\{1,3\}$.
    In particular, the other two edges are covered by body atoms.
    Therefore, $|\sem{Q(\X_0)}^{D_G}|\leq O(n^2)$, and we can simply enumerate all answers to $Q$ in time $O(n^{2+o(1)})$.
    Each answers results from an $\boldsymbol{t}\in \sem{Q(\var(Q))}$ and can be mapped to a $\bv:=f^{-1}(\boldsymbol{t})\in V^{[3]}$ where $\bv[1,2], \bv[2,3]\in E(G)$.
    In that case, $\boldsymbol{t}:=(\bv[\phi^{-1}(X)])_{X\in\X_0}\in \sem{Q}$ and $(\boldsymbol{t}[X])[1]=\bv[1], (\boldsymbol{t}[X'])[3]=\bv[3]$ for appropriate $X,X'\in \X_0$.
    Thus, we can simply check whether $\bv[1,3]\in E(G)$ to assert that $G$ contains a triangle.
    Again, the logic also works the other way around as $f$ is a bijection.
    Hence, if $G$ contains a triangle, we would detect it with this method.

    \textbf{Claim (2):} We first notice that $Q$ covers no edge as $\phi^{-1}(\X_0)=[k]$ and
    \begin{align*}
        g\colon \sem{Q(\var(Q))}^{D_G}&\rightarrow \sem{Q(\X_0)}^{D_G},\\
        (\bv[\phi^{-1}(X)])_{X\in var(Q)}&\mapsto (\bv[\phi^{-1}(X)])_{X\in \X_0}
    \end{align*}
    is a bijection as $\bigcup_{X\in\var(Q)}\phi^{-1}(X)=[k]=\bigcup_{X\in\X_0}\phi^{-1}(X)$.
    With the bijection $f$ from Lemma~\ref{lem:database} and assuming an oracle for $Q$ using $O(N^{k/\wed(\phi)-\epsilon})=O(n^{k-\epsilon})$ time for preprocessing, we can enumerate $K_k(G)=\{f^{-1}(g^{-1}(\x_0))\mid \x_0\in \sem{Q}\}$ with constant delay.
    In total, this requires $O(n^{k-\epsilon}+|K_k(G)|)$ time to output $K_k(G)$, which would contradict the \kenum.

    \textbf{Claim (3):} If we assume an oracle for $Q$ which uses $O(N^{k/\wed(\phi)-\epsilon})=O(n^{k-\epsilon})$ time for preprocessing, we can enumerate the tuples $\sem{Q}$ in $O(n^{k-\epsilon} + n^{|\phi^{-1}(\X_0)|})$ total time.
    Note that any tuple of $\sem{Q}^{D_G}$ is of the form
    $$\boldsymbol{t}=(\bv_0[\phi^{-1}(X)])_{X\in \X_0}$$
    where we pick $\bv_0\in V^{\phi^{-1}(\X_0)}$.
    Thus, there are at most $|V|^{|\phi^{-1}(\X_0)|}=n^{|\phi^{-1}(\X_0)|}< n^{k-1}$ of them.
    So, in time $O(n^{k-\epsilon})$, we can compute Equation~\eqref{eq:lem:sum} from Lemma~\ref{lem:database} which is a non-empty sum if and only if $G$ contains a $k$-clique.
    Thus, this would violate the \kcomb.

    \textbf{Claim (4):} We essentially use the same logic as for claim (1) but adapted to the hyperclique setting.
    That is, we assume an oracle for $Q$ using $O(N^{k/\wed(\phi)-\epsilon}) = O(n^{k-\epsilon})$ time for preprocessing and, if $Q$ covers no edge, we simply return true if a result exists.
    Repeating arguments, a result exists in $\sem{Q}$ if and only if there exists a $\boldsymbol{t}\in \sem{Q(\var(Q))}$.
    This can bijectively (Lemma~\ref{lem:database}) be mapped to a $\bv:= f^{-1}(\boldsymbol{t})\in V^{[k]}$ such that $w(\bv)\neq 0$.
    I.e., $\bv$ forms a $(k,l)$-hyperclique in $G$.
    This logic also goes in the other direction and any hyperclique in $G$ ensures that $\sem{Q}$ is non-empty.

    If $Q$ does cover an edge, then  $\phi^{-1}(\X_0) \neq [k]$ due to $\phi$ being non-pathological.
    Thus, similar to before, $|\sem{Q(\X_0)}|= O(n^{k-1})$.
    Therefore, we can simply go though all $\boldsymbol{t}\in \sem{Q}$ and check the remaining edges $e\in \binom{[k]}{l}$ that are covered by the head $Q$.
    That is, $e\subseteq \phi^{-1}(\X_0)$.
    Due to Lemma~\ref{lem:database}, each $\boldsymbol{t}\in \sem{Q}$ is of the form $(\bv_0[\phi^{-1}(X)])_{X\in \X_0}$ for some $\bv_0\in V^{\phi^{-1}(\X_0)}$.
    Thus, we check $\bv_0[e]\in E(G)$ for all $e\in \binom{[k]}{l}$ covered by $Q$.
    As the other edges are covered by body atoms, this constitutes the existence of a $(k,l)$-hyperclique in $G$.

    Conversely, a hyperclique $\bv\in V^{[k]}$ in $G$ leads to $f(\bv)\in \sem{Q(\var(Q))}$ and $f(\bv)[\X_0]\in \sem{Q}$, ensuring that none is missed.
    Thus, the assumed oracle would contradict the \klboolean.
\end{proof}

\section{Appendix for Section~\ref{sec:fd}}

We begin by describing the obstructions we use in the proof of Proposition~\ref{prop:existEmb}.
To that end, we first define specific sub-queries.

\begin{definition}
    Given a query, $Q(\X_0)\leftarrow R_1(\X_1), \dots, R_r(\X_r)$, and a subset of its variables $\X\subseteq \var(Q)$, we denote with $Q_{\X}$ the sub-query
    $$Q_{\X}(\X_0\cap\X) \leftarrow R_{\X_i\cap \X}(\X_i\cap \X), \quad i\colon R_i \text{ is not dominated},$$
    where
    $R_i(\X_i)$ is \textit{dominated} by $R_{i'}(\X_{i'})$ when $\X_i\cap \X\subsetneq \X_{i'}\cap\X$.
    If two body atoms
    in $Q$ contain the same variables of $\X$, they
    produce one body atom in $Q_{\X}$.
\end{definition}
\begin{theorem}[\cite{DBLP:conf/csl/BaganDG07, DBLP:phd/hal/BraultBaron13}]
\label{thm:struc}
    Let $Q(\X_0)$ by a query.
    Then, $Q$ is cyclic if and only if there exists a subset $\X:=\{X_1,\dots,X_k\}\subseteq \var(Q)$ such that $k\geq 3$ and either
    $$Q_{\X}()\leftarrow R_{\X\setminus\{X_1\}}(\X\setminus\{X_1\}), \dots, R_{\X\setminus\{X_k\}}(\X\setminus\{X_k\})$$
    or
    $$Q_{\X}()\leftarrow R_{X_{1}X_k}(X_1,X_k), R_{X_1X_2}(X_1,X_2), \dots, R_{X_{k-1}X_k}(X_{k-1},X_k).$$
    Further, $Q(\X_0)$ is acyclic and not free-connex if and only if there exists a subset $\X:=\{X_1,\dots,X_k\}\subseteq \var(Q)$ such that $\X\cap\X_0=\{X_1,X_k\}, k\geq 3$ and
    $$Q_{\X}(X_1,X_k)\leftarrow R_{X_1X_2}(X_1,X_2), \dots, R_{X_{k-1}X_k}(X_{k-1},X_k).$$
\end{theorem}

That is, if $Q$ (usually $Q^{\Delta}$) is cyclic, we can essentially find a $(k,k-1)$-hyperclique $H_{k,k-1}$ or a $k$-cycle $C_k$ in $Q$.
If $Q$ is acyclic but not free-connex, we can find a $k$-path $P_k$ in $Q$ where the endpoints are the output variables.
Using these characterizations, we can prove that $(Q,\Delta)$ admits a non-pathological embedding if only if it is not free-connex\footnote{The techniques used to prove claim (1) and (2) are similar to those used in \cite{DBLP:journals/mst/CarmeliK20} and the existence of these embeddings are implicitly used to prove their lower bounds.}.

\propexistEmb*

\begin{proof}
We prove each claim individually.

\textbf{Claim (1):}
As $(Q,\Delta)$ is FD-acyclic but not FD-free-connex, $Q^{\Delta}$ contains a join tree $(T,\chi)$ and due to Theorem~\ref{thm:struc}, there exist $\X=\{X_1,\dots,X_k\}\subseteq \var(Q)$ such that $\X^{\Delta}_0\cap \X=\{X_1,X_k\}, k\geq 3$ and
$$Q^\Delta_{\X}(X_1,X_k)\leftarrow R_{X_1X_2}(X_1,X_2), \dots, R_{X_{k-1}X_k}(X_{k-1},X_k).$$
We aim to define a $\phi\colon K_3\embs (Q,\Delta)$.
To that end, note that $X_1X_2$ appear together in a relation in $Q^{\Delta}$ as well as $X_2X_3$, and $X_3X_4$, ..., up to $X_{k-1}X_k$.
However, there are no cords, i.e., $X_iX_j$ do not appear together for $|i-j|>1$.
Thus, the regions $\chi^{-1}(X_1),\dots,\chi^{-1}(X_k)$ come one after each other in $T$ and only successive regions overlap.
In particular $\chi^{-1}(X_1)$ and $\chi^{-1}(X_k)$ do not overlap and there is a unique path $P=t_1,\dots,t_s\subseteq V(T)$ such that $t_1$ is the only node from $\chi^{-1}(X_1)$ and $t_s$ is the only node from $\chi^{-1}(X_k)$.
Then, let $V(T)=V_{\text{left}}\cup V_{\text{mid}} \cup V_{\text{right}}$ be a partitioning where: $V_{\text{left}}$ contains those nodes who's closest path node is $t_1\in P$; $V_{\text{right}}$ contains those nodes who's closest path node is $t_s\in P$; and $V_{\text{mid}} $ contains those nodes who's closest path node is one of $t_2,\dots,t_{s-1}\in P$.
Note that $V_{\text{mid}}$ may be empty when $s=2$ but the other two are never empty.

Then, clearly, $\chi^{-1}(X_1)\subseteq V_{\text{left}}$ while $\chi^{-1}(X_k)\subseteq V_{\text{right}}$.
Further, $V_{\text{left}}\cup V_{\text{mid}}$ and $V_{\text{right}}\cup V_{\text{mid}}$ are connected.
For any connected subset $V'\subseteq V(T)$ we claim that $\chi(V')$ is closed under the application of functional dependencies $\delta =R\colon \Z\rightarrow \Y \in \Delta$.
To that end, consider the connected region $V_{\Z}:=\bigcap_{Z\in\Z}\chi^{-1}(Z)\subseteq V(T)$.
Then, $V'$ must either intersect $V_{\Z}$ or $V'$ is fully contained in one of the connected components of $T-V_{\Z}$.
In the first case, $\chi(v)$ for $v\in V'\cap V_{\Z} $ is contained in some $\X^{\Delta}_i$ and, hence, $\Y\subseteq \chi(v)\subseteq \chi(V')$ as already $\Z\subseteq \chi(v)\subseteq \X^{\Delta}_i$.
In the second case, $\chi(V')\cap \Z\subsetneq \Z$ as no connected component of $T-V_{\Z}$ contains all of $\Z$ and thus, $\delta$ is not applicable.
Hence, $\chi(V')^\Delta =\chi(V')$ as claimed.
Crucially, note that
$$\chi(V_{\text{left}}\cup V_{\text{mid}})^{\Delta}=\chi(V_{\text{left}}\cup V_{\text{mid}}),\quad \chi(V_{\text{right}}\cup V_{\text{mid}})^{\Delta}=\chi(V_{\text{right}}\cup V_{\text{mid}}), \quad (\X_0^{\Delta})^{\Delta}=\X_0^{\Delta}. $$
Thus, we construct $\phi\colon K_3 \embs (Q,\Delta)$ in the following way:
$\phi(c_1)\subseteq \var(Q)\setminus \chi(V_{\text{right}}\cup V_{\text{mid}})$ shall be the minimal set that contains $X_1$ and for every $\Z\rightarrow \Y\in \Delta$ where $\phi(c_1)\cap \Y \neq \emptyset,$ we require $\Z\setminus \chi(V_{\text{right}}\cup V_{\text{mid}}) \subseteq \phi(c_1)$.
Note that $\phi(c_1)$ is well-defined as $X_1\in \var(Q)\setminus \chi(V_{\text{right}}\cup V_{\text{mid}})$.
Also note that $\Z\setminus \chi(V_{\text{right}}\cup V_{\text{mid}})=\emptyset$ implies $\Y\subseteq \chi(V_{\text{right}}\cup V_{\text{mid}})$ and, hence, also $\Y\setminus \chi(V_{\text{right}}\cup V_{\text{mid}})=\emptyset$.
Thus, by construction, then $\phi(c_1) \cap \Y =\emptyset$.

We construct $\phi(c_3)$ in the same way but $\phi(c_3)\subseteq \var(Q)\setminus \chi(V_{\text{left}}\cup V_{\text{mid}})$ and seeded with $X_k\in\phi(c_3)$.
Lastly, $\phi(c_2)$ is also constructed in the same way but $\phi(c_2)\subseteq \var(Q)\setminus \X^{\Delta}_0$ and seeded with $\{X_2,\dots,X_{k-1}\}\subseteq \phi(c_2)$.
We claim $\phi\colon K_3\embs (Q,\Delta)$.

Note that for dependencies $\Z\rightarrow \Y\in \Delta$ we have shown $\phi(c_j)\cap \Y\neq \emptyset$ implies $\phi(c_j)\cap \Z\neq \emptyset$ for $j\in [3]$ individually.
Thus, also, $\phi^{-1}(\Y)\subseteq \phi^{-1}(\Z)$.

Further, we can show $wed(\phi)\leq 2$: Let $R_i(\X_i)$ be an arbitrary atom of $Q$.
Then, there exists a $v\in V(T)$ such that $\X_i^\Delta\subseteq \chi(v)$.
W.l.o.g., lets say $v\in V_{\text{right}}\cup V_{\text{mid}}$.
Then, $\phi(c_1)\subseteq \var(Q)\setminus \chi(V_{\text{right}}\cup V_{\text{mid}})$ and, hence, $c_1\not\in\phi^{-1}(\X^{\Delta}_i)\supseteq \phi^{-1}(\X_i)$.
Also, $[3]\neq \phi^{-1}(\X_0)$ as $\phi(c_2)\subseteq \var(Q)\setminus \X^{\Delta}_0\subseteq \var(Q) \setminus \X_0$.

Lastly, we have to show connectedness.
This is clear for $c_1,c_3$ as we start connected (at a single variable) and then backpropagate through dependencies $R_i(\X_i)\colon \Z\rightarrow \Y\in \Delta$ where $\Z\subseteq \Y\subseteq \X_i$ by definition.
For $c_2$, this requires some careful consideration when $k>3$.
To that end, let us assume for the moment that we only seed by $X_2$ which results in $\phi_{X_2}(c_2)$ and, individually, by $X_3$ which results in $\phi_{X_3}(c_2)$.
We claim they meet in an edge.
However, first note that $\phi_{X_2}(c_2), \phi_{X_3}(c_2)\subseteq \var(Q)$ are each individually connected.
Then, consider the $R_i(\X_i)$ that resulted in $R_{X_2X_3}(X_2,X_3)$ being in $Q^{\Delta}_{\X}$.
That is $\X_i^{\Delta}\cap \X =\{X_2,X_3\}$.
Then, there must be a sequence of dependencies
$$\Z_1\rightarrow \Y_1,\dots,\Z_d\rightarrow \Y_d\in \Delta$$
such that $\Z_{r}\subseteq \X_i\cup\bigcup _{j<r}\Y_j $ for all $r=1,\dots,d$ and $X_2\in \Y_d$ (similarly, such a sequence exists for $X_3$).
Then, through backpropagation $\phi_{X_2}(c_2)\cap \Z_d\neq \emptyset$ as $\phi_{X_2}(c_2)\cap \Y_d\neq \emptyset$ and we can trace
$$X^d\in \phi_{X_2}(c_2)\cap \Z_d\subseteq \X_i\cup\bigcup _{j<d}\Y_j$$
back to some $\Y_j$ with $j<d$ or $\X_i$.
Inductively, we always trace back to some $X^0\in \phi_{X_2}(c_2)\cap \X_i$.
Thus, applying this symmetrically for $\phi_{X_3}(c_2)$, they meet at the latest in $R_i(\X_i)$, i.e., $\phi_{X_2}(c_2)\cap \X_i \neq \emptyset$, $\phi_{X_3}(c_2)\cap \X_i\neq \emptyset$.
Therefore, $\phi_{X_2}(c_2)\cup \phi_{X_3}(c_2)$ is connected.
Actually, there is nothing special about $X_2X_{2+1}$ and, hence, $\phi(c_2)$ is connected in general.

Consequently, $\phi$ is an embedding and since $wed(\phi)\leq 2, [3]\neq \phi^{-1}(\X_0)$ it is non-pathological, i.e., $\phi\colon K_3\embs (Q,\Delta)$.

\textbf{Claim (2):}
As $(Q,\Delta)$ is FD-cyclic, due to Theorem~\ref{thm:struc}, one of two structures have two exists.
First we consider the case where exist $\X=\{X_1,\dots,X_k\}\subseteq \var(Q)$ such that $k\geq 3$ and
$$Q^\Delta_{\X}()\leftarrow R_{\X\setminus X_1}(\X\setminus \{X_1\}), \dots, R_{\X\setminus X_k}(\X\setminus \{X_k\}).$$
We aim to define a $\phi\colon H_{k,k-1}\embs (Q,\Delta)$.
To that end, similar to the previous claim, we define $\phi$ individually for each clique node $c_1,\dots,c_k$, via backpropagation through dependencies.
That is, $\phi(c_j)\subseteq \var(Q)$ shall be the minimal set that contains $X_j$ and for every $Z\rightarrow \Y\in \Delta$ ($\Delta$ only contains simple FDs) where $\phi(c_j)\cap \Y \neq \emptyset,$ we require $Z\in \phi(c_j)$.
Clearly, $\phi(c_j)$ is well-defined and $\phi$ respects the dependencies $\Delta$.

Furthermore, $\phi$ is connected as each $\phi(c_j)$ is seeded connected and we then backpropagate through dependencies $R\colon Z\rightarrow \Y\in \Delta$.
Also for each $X_j\in \X$ there exists a body atom $R_i(\X_i)$ of $Q$ such that $\X \setminus \{X_j\}\subseteq \X_i^{\Delta}$.
Thus, for each $X_{j'}, j'\neq j$ there is a sequence of dependencies
$$Z_1\rightarrow \Y_1,\dots,Z_d\rightarrow \Y_d\in \Delta$$
such that $Z_{1}\in \X_i$ and $Z_{r+1}\in \Y_r$ for $r=1,\dots,d-1$, and $X_{j'}\in \Y_d$.
By construction, $Z_d,\dots,Z_1\in \phi(c_{j'})$ and, in particular $c_{j'}\in \phi^{-1}(\X_i)$
As this holds for all $j'\neq j$, we have
$$\{c_1,\dots,c_{j-1},c_{j+1},\dots,c_k\}\subseteq \phi^{-1}(\X_i).$$
A similar argument, however, ensures that $c_j\not\in
\phi^{-1}(\X_i)$ as otherwise $\X^{\Delta}_i$ would contain all of $\X$, contradicting the structure of $Q^{\Delta}_{\X}$.
Hence, $\phi$ is non-pathological and, indeed, $\phi\colon H_{k,k-1}\embs (Q,\Delta)$.

A similar construction works for the case that $Q^{\Delta}$ has the following substructure instead ($\X=\{X_1,\dots,X_k\}, k\geq 3$):
$$Q^\Delta_{\X}()\leftarrow R_{X_1X_k}(X_1,X_k), R_{X_1X_2}(X_1,X_2), \dots, R_{X_{k-1}X_k}(X_{k-1},X_k).$$
We construct $\phi$ again by backpropagation but aim for a $\phi\colon K_3\embs (Q,\Delta)$.
Concretely, $\phi(c_1)\subseteq \var(Q)$ shall be the minimal set that contains $X_1$ and for every $Z\rightarrow \Y\in \Delta$ where $\phi(c_1)\cap \Y \neq \emptyset,$ we require $Z\in \phi(c_1)$.
Then, $\phi(c_2)$ is constructed in the same way but seeded with $\{X_2,\dots,X_{k-1}\}$, and $\phi(c_3)$ is also constructed in the same way but seeded with $X_k$.
Clearly, $\phi(c_1)$ and $\phi(c_3)$ are connected.
Moreover, $\phi(c_2)$ is also connected by an argument similar to the one used in claim (1).
That is, observe that backtracking from $X_2$ and $X_3$ must meet at some point (at the relation $R_i(\X_i)$ such that $\X_i^{\Delta}\cap \X=\{X_2,X_3\}$), and so must $X_3,X_4$, and so on.
Then, as for any body atom $R_i(\X_i)$ of $Q$, the set $\X$ intersects $\X^{\Delta}_i$ at most at two consecutive $X_jX_{j+1}$ (with modular $k$ arithmetic in the index), also $\phi^{-1}(X_i)$ can be at most be of size $2$.
I.e., $\wed(\phi)\leq 2$ and $\phi$ is non-pathologic.
Clearly, each triangle edge can be covered by a body atom and $\phi$ respects the dependencies.
Thus, $\phi\colon K_3\embs (Q,\Delta)$.

\textbf{Claim (3):}
The proof for claim (3) starts similar to that for claim (2), however, the addition of non-simple dependencies complicates the construction somewhat.
To start, let $\X=\{X_1,\dots,X_k\}, k\geq 3$ again be such that (we consider the cycle case later):
$$Q^\Delta_{\X}()\leftarrow R_{\X\setminus X_1}(\X\setminus \{X_1\}), \dots, R_{\X\setminus X_k}(\X\setminus \{X_k\}).$$
Then, we do not simply aim for a $(k,k-1)$-hyperclique embedding but use a lot more clique nodes.
Concretely, let us denote the dependencies as
$$\Delta=\{\delta_1=\Z_1\rightarrow \Y_1,\dots, \delta_{|\Delta|}=\Z_{|\Delta|}\rightarrow \Y_{|\Delta|}\}.$$
Now, instead of introducing a single clique node $c_j$ per $X_j\in \X$ as before, we will introduce a clique node per combination $(Z_1,\dots,Z_{|\Delta|})$ of choices
$$Z_1\in \Z_1,\dots,Z_{|\Delta|}\in \Z_{|\Delta|}.$$
That is, we have $|\Z_1|$-choices in the first position, $|\Z_2|$-choices in the second position, and so on.
Therefore, per $X_j\in \X$, we introduce $|\Z_1|\cdots |\Z_{|\Delta|}|$ many clique nodes.
Thus, in total, we use $K:=k\cdot |\Z_1|\cdots |\Z_{|\Delta|}|$ many clique nodes, i.e., we aim for an embedding $K_K\embs (Q,\Delta)$.
We index the clique nodes $K_K$ by $j$ and the combination of choices $(Z_1,\dots,Z_{|\Delta|})$ and group them by writing
$$\copies(c_j)=\left\{c^{Z_1 \cdots Z_{|\Delta|}}_j \,\middle|\, Z_1\in \Z_1,\dots,Z_{|\Delta|}\in \Z_{|\Delta|}\right\}.$$

Now for every such $c^{Z_1 \cdots Z_{|\Delta|}}_j$ we construct $\phi(c^{Z_1 \cdots Z_{|\Delta|}}_j)\subseteq \var(Q)$ similar to before.
That is, we define it as the smallest set containing $X_j$ and for each dependency $\delta_s=\Z_s\rightarrow \Y_s\in \Delta$ where $\phi(c^{Z_1 \cdots Z_{|\Delta|}}_j)\cap \Y_s\neq \emptyset$ we require (backpropagate) $Z_s\in \phi(c^{Z_1 \cdots Z_{|\Delta|}}_j)$.
Put differently, we backpropagate $c^{Z_1 \cdots Z_{|\Delta|}}_j$ through $\delta_s$ to the concrete pick $Z_s\in \Z_s$.
We claim that the resulting map $\phi$ is a non-pathological embedding $K_K\embs (Q,\Delta)$.

First, notice that $\phi$ respects every dependency $\delta_s=\Z_s\rightarrow \Y_s\in \Delta$ as each $c^{Z_1 \cdots Z_{|\Delta|}}_j\in \phi^{-1}(\Y_s)$ is propagated to some $Z_s\in \Z_s$ and, consequently, $\phi^{-1}(\Z_s)\supseteq \phi^{-1}(\Y_s)$.
Second, notice that each $\phi(c^{Z_1 \cdots Z_{|\Delta|}}_j)$ is connected (this argument for this was already used multiple times in this proof).

Further, we have to check that every pair $c^{Z_1 \cdots Z_{|\Delta|}}_j, c^{Z'_1 \cdots Z'_{|\Delta|}}_{j'}$ appears together is some $\phi^{-1}(\X_i)$.
To that end, fix a $\X_i$ such that $X_j,X_{j'}\in \X_i^{\Delta}$.
The structure of $Q^\Delta_{\X}$ ensures its existence.
Then, for $X_j$ (similar for $X_{j'}$), there exits a sequence of dependencies
$$\Z_{j_1}\rightarrow \Y_{j_1}, \dots, \Z_{j_d}\rightarrow \Y_{j_d}\in \Delta$$
such that $\Z_{j_r}\subseteq \X_i\cup \bigcup_{r'<r}\Y_{j_{r'}}$ for all $r=1,\dots,d$ and $X_j\in \Y_{j_d}$.
Then, by construction, $c^{Z_1 \cdots Z_{|\Delta|}}_j\in \phi^{-1}(Z_{j_d})$ and
$$Z_{j_d}\in \Z_{j_d}\subseteq \X_i\cup \bigcup_{r'<d} \Y_{j_{r'}}.$$
Thus, $c^{Z_1 \cdots Z_{|\Delta|}}_j$ also is in some $\phi^{-1}(\Y_{j_{r}})$ where $r<d$ or in $\phi^{-1}(\X_i)$.
In the first case, we can continue applying the same argument inductively until we conclude $c^{Z_1 \cdots Z_{|\Delta|}}_j\in \phi^{-1}(\X_i)$.
Symmetrically, we also conclude $c^{Z'_1 \cdots Z'_{|\Delta|}}_{j'} \in \phi^{-1}(\X_i)$.

Lastly, we have to check that $\phi$ is non-pathalogical.
As every edge is covered by some body atom, we only have to make sure that $\wed(\phi)<K$.
To that end, consider any $R_i(\X_i)$.
Then, there must be some $X_j\in \var(Q)\setminus \X^{\Delta}_i$ as not to contradict the structure of $Q^{\Delta}_{\X}$.
Further, for every dependency $\Z_s\rightarrow \Y_s\in \Delta$ where $\Y_s\not\subseteq \X^{\Delta}_i$, we know that there exists some $Z_s\in \Z_s\setminus \X^{\Delta}_i$ to pick.
For the remaining dependencies where $\Y_s\subseteq \X^{\Delta}_i$, we simply pick any $Z_s\in \Z_s$.
Then, we claim $c^{Z_1 \cdots Z_{|\Delta|}}_j\not \in \phi^{-1}(\X_i^{\Delta})\supseteq \phi^{-1}(\X_i)$.

To see that this claim must hold, assume towards a contradiction that $c^{Z_1 \cdots Z_{|\Delta|}}_j \in \phi^{-1}(\X_i^{\Delta})$.
As $\phi(c^{Z_1 \cdots Z_{|\Delta|}}_j)$ was seeded with $X_j$ and is only extended via backpropagation, there must have been a first dependency $\Z_s\rightarrow \Y_s\in \Delta$ that has led to a $Z_s\in \X^{\Delta}_i$ being added to $\phi(c^{Z_1 \cdots Z_{|\Delta|}}_j)$.
That is, before this backpropagation $\phi(c^{Z_1 \cdots Z_{|\Delta|}}_j)\subseteq \var(Q)\setminus \X_i^{\Delta}$.
Then, $\Y_s\not \subseteq \X_i^{\Delta}$ as $c^{Z_1 \cdots Z_{|\Delta|}}_j$ was already in $\phi^{-1}(\Y_s)$.
By selection $Z_s\in \Z_s \setminus \X_i^{\Delta}$.
However, this is a contradiction as at the same time $Z_s\in \X^{\Delta}_i$.

Consequently, $\phi\colon K_K\embs (Q,\Delta)$.

Again, an analog construction works for the case that $Q^{\Delta}$ has the following substructure instead ($\X=\{X_1,\dots,X_k\}, k\geq 3$):
$$Q^\Delta_{\X}()\leftarrow R_{X_1X_k}(X_1,X_k), R_{X_1X_2}(X_1,X_2), \dots, R_{X_{k-1}X_k}(X_{k-1},X_k).$$
That is, we simply use the clique nodes
$$\copies(c_1)\cup \copies(c_2)\cup \copies(c_3).$$
We backpropagate as before but: for nodes $c^{Z_1 \cdots Z_{|\Delta|}}_1\in \copies(c_1)$, we seed $\phi(c^{Z_1 \cdots Z_{|\Delta|}}_1)$ with $X_1$; for nodes $c^{Z_1 \cdots Z_{|\Delta|}}_2\in \copies(c_2)$, we seed $\phi(c^{Z_1 \cdots Z_{|\Delta|}}_2)$ with $X_2,\dots,X_{k-1}$; and for nodes $c^{Z_1 \cdots Z_{|\Delta|}}_3\in \copies(c_3)$, we seed $\phi(c^{Z_1 \cdots Z_{|\Delta|}}_3)$ with $X_k$.
Then, (by reusing arguments from before to ensure that $\phi$ is non-pathologic and an embedding) $\phi\colon K_K\embs (Q,\Delta)$ were $K:=3\cdot |\Z_1| \cdots  |\Z_{|\Delta|}|$.

\textbf{Claim (4):}
Let $(T,\chi)$ be an arbitrary free-connex join tree of $Q^{\Delta}$ and $\phi$ a arbitrary $K_{k}$-clique embedding (note that every hyperclique embedding is also a clique embedding) into $(Q,\Delta)$.
We aim to show that $\phi$ is pathological.
To that end, first let us assume that the head $Q$ is used to cover some clique edge.
Let $V_{0}\subseteq V(T)$ be such that $\chi(V_0)=\X^{\Delta}_0\supseteq \X_0$.
Then, let us merge all the nodes $V_0$ to a single node $v_0$ and denote the resulting tree $T'$ with $V(T')=\{v_0\}\cup V(T)\setminus V_0$.
Further, let us define $\chi'\colon V(T')\rightarrow 2^{\var(Q)}$ equal to $\chi$ on $V(T)\setminus V_0$ and $\chi'(v_0):=\chi(V_0)$.
Then, let us consider any two clique nodes $c_j,c_{j'}\in [k]$.
Each define a connected region
\begin{align*}
    V_{c_j}&:=\chi'^{-1}(\phi(c_j)):=\bigcup_{X\in \phi(c_j)}\chi'^{-1}(X)\subseteq V(T'),\\
    V_{c_{j'}}&:=\chi'^{-1}(\phi(c_{j'}))=\bigcup_{X\in \phi(c_{j'})}\chi'^{-1}(X)\subseteq V(T')
\end{align*}
of nodes that contain variables that are in the image of $c_j$ (resp. $c_{j'}$).
If $\{c_j,c_{j'}\}\subseteq \phi^{-1}(\X_0)$, then $v_0\in V_{c_j}$ and $v_0\in V_{c_{j'}}$.
Hence, they overlap.
If $\{c_j,c_{j'}\}\not\subseteq \phi^{-1}(\X_0)$, the edge $c_jc_{j'}$ is covered by some body atom $R_i(\X_i)$ where $\X_i\not \subseteq \X_0$ and there exists a $v\in V(T')$ such that $\X_i \subseteq \chi'(v)$.
Thus, in particular, $v\in V_{c_j}$ and $v\in V_{c_{j'}}$.
Hence, they overlap.
Consequently, as the $V_{c_j}$ all have a non-empty pairwise intersection, also (recall, they are connected regions of a tree)
$$\bigcap_{c_j\in [k]}V_{c_j}\neq \emptyset.$$
Let $v\in V(T')$ be in that intersection.
Then, $\phi^{-1}(\chi'(v))=[k]$.
If $v=v_0$, then $\phi^{-1}(\X_0)=[k]$ and $\phi$ is pathological.
Otherwise, there is a $R_i(\X_i)$ such that $\chi'(v)=\chi(v)\subseteq \X^{\Delta}_i$.
Thus, $\phi^{-1}(\X^{\Delta}_i)=[k]$
Then, there exists a sequence of dependencies
$$\Z_1\rightarrow \Y_1,\dots,\Z_d\rightarrow \Y_d\in \Delta$$
such that $\Z_r\subseteq \X_i\cup\bigcup_{r'<r}\Y_{r'}$ for $r=1,\dots,d$ and $\X^{\Delta}_i=\X_i\cup\bigcup_{r'} \Y_{r'}$.
Thus, as $\phi^{-1}(\Z_d)\supseteq \phi^{-1}(\Y_d)$ and $\Z_d\subseteq \X_i\cup\bigcup_{r'<d}\Y_{r'}$, we have
$\phi^{-1}(\X_i\cup \bigcup_{r'<d}\Y_{r'})=\phi^{-1}(\X^{\Delta}_i)=[k]$.
We can continue this argument inductively and conclude
$$\phi^{-1}(\X_i)= \dots =\phi^{-1}(\X_i\cup \bigcup_{r'\leq d}\Y_{r'})=\phi^{-1}(\X^{\Delta}_i)=[k].$$
I.e., $\wed(\phi)=k$ and $\phi$ is pathological.

However, we still have to consider the case when the head $Q$ is never used to cover some clique edge.
This case only requires a subset of the arguments before.
We can simply remain within $(T,\chi)$ and consider for $c_j\in [k]$ the connected regions
$$V_{c_{j}}:=\chi^{-1}(\phi(c_{j}))\subseteq V(T).$$
Using the same argument as before (every edge is covered by some body atom), we get
$$\bigcap_{c_j\in [k]}V_{c_j}\neq \emptyset.$$
Then, the witness $v$ implies that for some body atom $R_i(\X_i),$ we have $\phi^{-1}(\X_i)=\phi^{-1}(\X^{\Delta}_i)=[k]$.
I.e., $\wed(\phi)=k$ and $\phi$ is consequently pathological.
\end{proof}

\corcharacterization*

\begin{proof}
    This follows from a direct application of Proposition~\ref{prop:existEmb}.
    If $(Q,\Delta)$ is not FD-free-connex, then $(Q,\Delta)$ is either not FD-acyclic or FD-acyclic but not FD-free-connex.
    Hence, we can either apply Proposition~\ref{prop:existEmb}~(1) or~(3) and conclude that there exists an embedding $\phi\colon K_k\embs (Q,\Delta)$.
    When, $(Q,\Delta)$ is FD-free-connex, we can simply apply Proposition~\ref{prop:existEmb}~(4) to conclude that no embedding $\phi\colon K_k\embs(Q,\Delta)$ exits.

    For the other two statements, simply note that $(Q,\emptyset)$ is FD-free-connex if and only $Q$ is free-connex; and that $Q$ is acyclic if and only if its scalar version $Q()$ is acyclic.
    Recall, for scalar queries acyclicity and free-connexity both only ask for an arbitrary join tree.
\end{proof}

\thmdichotomy*

\begin{proof}
    \textbf{Claim (1):}  We have already explained in the preliminaries that $\sem{Q}$ can be computed in linear time when $(Q,\Delta)$ is FD-free-connex (see also \cite{DBLP:conf/csl/BaganDG07, DBLP:journals/mst/CarmeliK20, DBLP:conf/pods/KhamisNS16, DBLP:journals/jcss/PichlerS13}).

    \textbf{Claim (2):} If $(Q,\Delta)$ is FD-acyclic but not FD-free-connex we can apply Proposition~\ref{prop:existEmb}~(1) and then Theorem~\ref{thm:lower}~(1).

    \textbf{Claim (3):} If $(Q,\Delta)$ is FD-cyclic and all dependencies in $\Delta$ are simple we can apply Proposition~\ref{prop:existEmb}~(2) and then Theorem~\ref{thm:lower}~(1) when $k=3$ and Theorem~\ref{thm:lower}~(4) when $k>3$.

    \textbf{Claim (4):} If $(Q,\Delta)$ is FD-cyclic and $Q^{\Delta}$ is a full query (note that $Q$ being a full queries implies that $Q^{\Delta}$ is also a full query) we can apply Proposition~\ref{prop:existEmb}~(3).
    Then, $\phi(\X^{\Delta}_0)=[k]$ by construction.
    As $\phi$ respects the dependencies $\Delta$, also $\phi^{-1}(\X_0)=[k]$ (this argument was used and proven in the proof of Proposition~\ref{prop:existEmb}~(4)).
    Hence, we can apply Theorem~\ref{thm:lower}~(2).

    \textbf{Claim (5):} If $(Q,\Delta)$ is FD-cyclic we can apply Proposition~\ref{prop:existEmb}~(3) and then Theorem~\ref{thm:lower}~(3).
\end{proof}

\section{Appendix for Section~\ref{sec:pc}}
\label{app:sec5}
\begin{figure}[ht]
    \centering

    \begin{minipage}{0.8\textwidth}
    \centering
    \small
    \texttt{Access}\\[0.5em]
    \begin{tabular}{|l|l|l|}
    \hline
    \texttt{PersonID} & \texttt{RoomID} & \texttt{Level} \\ \hline
    Ava    & Beacon Hall & 0 \\ \hline
    Ben    & Beacon Hall & 1 \\ \hline
    Cole   & Delta Hall  & 0 \\ \hline
    Dan    & Delta Hall  & 1 \\ \hline
    Emma   & Gala Hall   & 2 \\ \hline
    Finn   & Jade Hall   & 2 \\ \hline
    Porter & Beacon Hall & 3 \\ \hline
    Porter & Delta Hall  & 2 \\ \hline
    Porter & Gala Hall   & 1 \\ \hline
    Porter & Jade Hall   & 1 \\ \hline
    \end{tabular}
    \end{minipage}

    \vspace{1em} %

    \begin{minipage}{0.45\textwidth}
    \centering
    \small
    $\texttt{Access}_{\texttt{PersonID}}$\\[0.5em]
    \begin{tabular}{|l|l|l|}
    \hline
    \texttt{PersonID} & \texttt{RoomID} & \texttt{Level} \\ \hline
    Ava    & Beacon Hall & 0 \\ \hline
    Ben    & Beacon Hall & 1 \\ \hline
    Cole   & Delta Hall  & 0 \\ \hline
    Dan    & Delta Hall  & 1 \\ \hline
    Emma   & Gala Hall   & 2 \\ \hline
    Finn   & Jade Hall   & 2 \\ \hline
    \end{tabular}
    \end{minipage}
    \hfill
    \begin{minipage}{0.45\textwidth}
    \centering
    \small
    $\texttt{Access}_{\texttt{RoomID}}$\\[0.5em]
    \begin{tabular}{|l|l|l|}
    \hline
    \texttt{PersonID} & \texttt{RoomID} & \texttt{Level} \\ \hline
    Porter & Beacon Hall & 3 \\ \hline
    Porter & Delta Hall  & 2 \\ \hline
    Porter & Gala Hall   & 1 \\ \hline
    Porter & Jade Hall   & 1 \\ \hline
    \end{tabular}
    \end{minipage}

    \caption{ The relations \texttt{Access} and a partitioning of it $\texttt{Access}=\texttt{Access}_{\texttt{PersonID}}\cup \texttt{Access}_{\texttt{RoomID}}$.}
    \label{fig:pc-example}
\end{figure}

\begin{example}
A partition constraint helps partition relations into subrelations, each having a small degree constraint.
To that end, consider the relation \texttt{Access} depicted in Fig.~\ref{fig:pc-example}.
Further, let $\Y=\{\texttt{PersonID},\texttt{RoomID}\}$, $\cZ=\{\{\texttt{PersonID}\},\{\texttt{RoomID}\}\}\subseteq 2^{\Y}$, and $d=1$.
Then, the partition constraint $\gamma:\cZ \xrightarrow{d}\Y$ is satisfied by the relation $\texttt{Access}\vDash\gamma$ since we can partition $\texttt{Access}=\texttt{Access}_{\texttt{PersonID}}\cup \texttt{Access}_{\texttt{RoomID}}$ where
$\texttt{Access}_{\texttt{PersonID}}$ and $\texttt{Access}_{\texttt{RoomID}}$ are also depicted in Fig.~\ref{fig:pc-example}.
That is, we have to check that
$$\texttt{Access}_{\texttt{PersonID}} \vDash \texttt{PersonID} \xrightarrow{1} \texttt{PersonID}, \texttt{RoomID},\quad \texttt{Access}_{\texttt{RoomID}} \vDash \texttt{RoomID} \xrightarrow{1} \texttt{PersonID}, \texttt{RoomID}.$$
Notice that every person only appears once in $\texttt{Access}_{\texttt{PersonID}}$ while every room only appear once in $\texttt{Access}_{\texttt{RoomID}}$.

A natural scenario in which such a relation with a PC could exists is when the \texttt{Access} relation records which people have access to which rooms along with the level of access at a university.
Most users (students and faculty) only need access to a
limited set of rooms (lecture halls and offices); their access is captured in
$\texttt{Access}_{\texttt{PersonID}}$. In contrast, caretaker personnel such as porters
require access to many rooms, but each room needs only a small number
of caretakers; their access is captured in $\texttt{Access}_{\texttt{RoomID}}$. The PC $\gamma$ captures this natural partitioning of $\texttt{Access}$ into $\texttt{Access}_{\texttt{PersonID}} \cup
\texttt{Access}_{\texttt{RoomID}}$. This example has been adapted from~\cite{DBLP:conf/icdt/DeedsM25}.
\end{example}

\corlowerPc*

\begin{proof}

When $\phi\colon H_{k,l}\embs (Q,\Gamma)$ then $\phi^{-1}(\Y)\subseteq \phi^{-1}(\Z_{\phi,\gamma})$ for $\gamma=\cZ\xrightarrow{d}\Y\in \Gamma$.
Thus, $\phi\colon H_{k,l}\embs (Q,\Delta_{\phi})$
for
$$\Delta_\phi = \{\Z_{\phi,\gamma} \rightarrow \Y \mid \gamma = \cZ\xrightarrow{d}\Y\in \Gamma \}.$$
Then, we can give a linear time (trivial) reduction from solving $(Q,\Delta_{\phi})$ to solving $(Q,\Gamma)$.
That is, let $D$ be a database for $Q$ such that $D\vDash \Delta_{\phi}$.
Then, for each dependency $\gamma = R_i\colon \cZ\xrightarrow{d}\Y\in \Gamma$, we can write the partitioning $R_i=R_{\Z_{\phi,\gamma}} \cup \emptyset \cup \dots \cup \emptyset$ where $R_{\Z_{\phi,\gamma}}$.
Clearly, for any $\z\in \dom^{\Z_{\phi,\gamma}}$ we have
$$R_{\Z_{\phi,\gamma}}[\Y\mid \z] \leq 1.$$
Thus, $R_i\vDash \gamma$.
As $\gamma\in \Gamma$ was arbitrary, also $D\vDash \Gamma$.
Hence, if we could enumerate the answers to $(Q,\Gamma)$ with constant delay and $O(f(|D|))$ time preprocessing for some function $f$, then we can also do the same for $(Q,\Delta_{\phi})$.
Conversely, if enumerating the answers to $(Q,\Delta_{\phi})$ with constant delay and $O(f(|D|))$ time preprocessing contradicts some conjecture, enumerating the answers to $(Q,\Gamma)$ with constant delay and $O(f(|D|))$ time preprocessing contradicts the same conjecture.
\end{proof}

\corexistEmbPc*

\begin{proof}
First, we explain why Proposition~\ref{prop:existEmb} remains true.
To that end, let us first consider claims (1)--(3).
A query $Q$ together with some partition constraints $\Gamma=\{\cZ_j\xrightarrow{d_j}\Y_j \mid j\}$ is defined to be PC-acyclic (resp. PC-free-connex) when $(Q,\Delta)$ is FD-acyclic (resp. FD-free-connex) for any choice of
    $$\Delta=\{R\colon\Z_{\gamma}\rightarrow \Y\mid \gamma=R\colon\cZ\xrightarrow{d}\Y\in \Gamma\}$$
where $\Z_{\gamma}\in \cZ$ for $\gamma=\cZ\xrightarrow{d}\Y\in \Gamma$.
Thus, if $(Q,\Gamma)$ is PC-cyclic (resp. PC-acyclic and not PC-free-connex), there exists some $\Delta =\{\Z_j\rightarrow \Y_j\mid j\}, \Z_j\in \cZ_j$ such that $(Q,\Delta)$ is FD-cyclic (resp. FD-acyclic and not FD-free-connex).
Moreover, if $\Gamma$ only consists of simple constraints also $\Delta$ must consist of simple constraints.
Then, Proposition~\ref{prop:existEmb} ensures that there exists an embedding $\phi\colon H_{k,l}\embs (Q,\Delta)$ where $l=2$ or $l=k-1$ depending on the claim.
Of course, also $\phi\colon H_{k,l}\embs (Q,\Gamma)$ as for all $\cZ_j\xrightarrow{d_j}\Y_j\in\Gamma$ we have $\phi^{-1}(\Z_j)\supseteq \phi^{-1}(\Y_j)$ where $\Z_j\in \cZ_j$.

Hence, only claim (4) remains.
To that end, towards a contradiction, assume $(Q,\Gamma)$ is PC-free-connex and $\phi\colon H_{k,l}\embs (Q,\Gamma)$ is not pathological.
Then, for every $\gamma = \cZ\xrightarrow{d}\Y\in \Gamma $, there exists a $\Z_\gamma\in \cZ$ such that $\phi^{-1}(\Z_\gamma)\supseteq \phi^{-1}(\Y)$.
Consequently, $\phi\colon H_{k,l}\embs (Q,\Delta_{\phi})$ where
$$\Delta_\phi := \{\Z_{\gamma} \rightarrow \Y \mid \gamma = \cZ\xrightarrow{d}\Y\in \Gamma \}.$$
However, as $(Q,\Gamma)$ is PC-free-connex also $(Q,\Delta_{\phi})$ is FD-free-connex.
Then, by Proposition~\ref{prop:existEmb}~(4), $\phi$ is pathologic which is a contradiction.

Now for the extension of Corollary~\ref{cor:characterization}.
If $(Q,\Gamma)$ is not PC-free-connex, then $(Q,\Gamma)$ is either PC-cyclic (a $(Q,\Delta)$ is PC-cyclic) or $(Q,\Gamma)$ is PC-acyclic but not PC-free-connex.
Then, claim~(1) or~(3) ensures the existence of an embedding $\phi\colon K_k\embs (Q,\Gamma)$.
Conversely, if $(Q,\Gamma)$ is PC-free-connex, then every embedding into $(Q,\Gamma)$ is pathological due to claim~(4).
\end{proof}

\thmpcLinear*

\begin{proof}
    We prove the theorem directly in the general semiring setting of Section~\ref{sec:semiring} (i.e., for sum produce queries and $\S$-databases, enumerating $\sem{Q}$ together with the annotations); the statement in Section~\ref{sec:pc} is the special case using the trivial single element semiring $\S=\top$, and the general statement establishes the corresponding part of Theorem~\ref{thm:semiring}.

    To compute $\sem{Q}$ in linear time (and constant delay), start by applying the linear time constant approximation algorithm of~\cite{DBLP:conf/icdt/DeedsM25} for each dependency $\gamma=R\colon \cZ\xrightarrow{d}\Y\in \Gamma$ to arrive at partitionings $R=\bigcup_{\Z\in \cZ}R_{\gamma, \Z}$ that witness Equation~\eqref{eq:leqd} up to a constant factor.
    That is, for some constant $c$ we have for all $\Z\in \cZ, \z\in \dom^{\Z}$
    $$R_{\gamma, \Z}[\Y\mid \z]\leq cd.$$
    Then, for each dependency $\gamma= R_i\colon \cZ \xrightarrow{d} \Y\in \Gamma$ we select a $\Z_{\gamma}\in \cZ$ to construct a slice of the database $D$ as follows:
    In the database $D_{(\Z_\gamma)_{\gamma\in \Gamma}}$, we restrict the support of each relation $R$ to only $R_{\gamma,\Z_{\gamma}}$.
    When multiple dependencies talk about the same relation, we intersect the relations, making the partitioning even finer.
    That is, formally
    $$D_{(\Z_\gamma)_{\gamma\in \Gamma}}:=\left(R^{D_{(\Z_\gamma)_{\gamma\in \Gamma}}}_1 := \bigcap_{\gamma=R_1\colon \cZ\xrightarrow{d}\Y\in \Gamma}R_{1,\gamma,\Z_{\gamma}}, \dots\right)$$
    with annotation
    $$R^{D_{(\Z_\gamma)_{\gamma\in \Gamma}}}_1(\bm x_1):=R_1(\bm x_1),\dots $$
    Constructed as such,
    \begin{align}
    D_{(\Z_\gamma)_{\gamma\in \Gamma}}\vDash \{R\colon\Z_{\gamma}\xrightarrow{c}\Y\mid \gamma = \cZ\xrightarrow{d}\Y\in \Gamma\}
    \label{eq:database}
    \end{align}
    for a large enough constant $c$.
    For simplicity, let us assume some arbitrary order of the choices $(\Z_\gamma)_{\gamma\in \Gamma}$ and denote the databases on the left hand side of Equation~\eqref{eq:database} as $D_1,\dots, D_{c'}$, where $c'=O(1)$ is simply some constant.
    Further, let us denote the the dependencies on the right hand side of Equation~\eqref{eq:database} as $\Delta_1,\dots,\Delta_{c'}$ which we interpret as functional dependencies by ignoring $c$.

    Then, in each $D_j$, we can simply extend each relation to $R^{\Delta_j}_i(\X_i^{\Delta_j})$ where $|R^{\Delta_j}_i| \leq c^{|\Gamma|}|R_i|=O(|R_i|)$.
    As $Q^{\Delta_j}(\X_0^{\Delta_j})$ is free-connex, we can enumerate $\sem{Q^{\Delta_j}}^{D_j}$ with constant delay after linear-time preprocessing using the free-connex join tree \cite{DBLP:conf/csl/BaganDG07, DBLP:conf/pods/KhamisNS16, DBLP:journals/jcss/PichlerS13}.

    Thus, after a common linear-time preprocessing phase, we could start enumerating $\sem{Q^{\Delta_1}}$ (evaluated over $D_1$), then, $\sem{Q^{\Delta_2}}$, and so on with only constant delay between outputs.
    However, doing this naively, a couple of problems arise.
    First, it may be that some $\X_0^{\Delta_j}\neq \X_0$ and, thus, the tuples $\x_0^{\Delta_j}$ in $\sem{Q^{\Delta_j}}$ have the wrong schema.
    This can be fixed by projecting to $\x_0^{\Delta_j}[\X_0]$.
    However, it may happen that two different tuples are projected to the same output, interfering with the goal of non-repetition.
    Actually, it can also happen that $\sem{Q^{\Delta_j}}$ and some other $\sem{Q^{\Delta_{j'}}}, j\neq j'$ share solutions, leading to similar problems.
    Further, it may happen that $\sem{Q}(\x^{\Delta_j}_0[\X_0])\neq \sem{Q^{\Delta_j}}(\x_0^{\Delta_j})$.
    This happens in particular due to ``undercounting'' as $\x^{\Delta_j}_0[\X_0]$ may also be produced in other ways than only from the particular $\x^{\Delta_j}_0$.

    However, all of these problems can be fixed by making use of two simple ideas:
    First, as each tuple will only be output a constant number of times (per database $D_j$ at most $c^{|\Gamma|}=O(1)$ many times), we can apply the Cheater's Lemma \cite{DBLP:journals/tods/CarmeliK21} to de-duplicate and, second, when we want to output $\x_0\in\dom^{\X_0}$, we compute the correct value $\sem{Q}(\x_0)$ by computing the following sum:
    $$\sem{Q}(\x_0)=\bigoplus_{j}\bigoplus_{\x_0^{\Delta_j}\in \sem{Q^{\Delta_j}}\colon \x_0=\x_0^{\Delta_j}[\X_0]}\sem{Q^{\Delta_j}}(\x_0^{\Delta_j})$$
    That is, we go though all of extension of $\x_0$ to $\X_0^{\Delta_j}$ and compute their annotation in $\sem{Q^{\Delta_j}}$.
    Per $\x_0$, there are at most $c'c^{|\Gamma|}=O(1)$ many extension $\x_0^{\Delta_j}$ to consider.
    As the dependencies are witnessed by relations, computing the extensions also only takes constant time.
    Further, as we have fully preprocessed free-connex join trees for each $Q^{\Delta_j}$, this look-up only takes constant time.
    Thus, the whole sum can be computed in constant time for a concrete $\x_0$.

    Note that the equation is correct as we can expand the right hand side to
    \begin{align*}
        \bigoplus_{j}&\bigoplus_{\x_0^{\Delta_j}\in \sem{Q^{\Delta_j}}^{D_j}\colon \x_0=\x_0^{\Delta_j}[\X_0]}\sem{Q^{\Delta_j}}(\x_0^{\Delta_j})\\
        &=\bigoplus_{j}\bigoplus_{\substack{\x\in \dom^{\var(Q)}, \x_0=\x[\X_0]\\ \forall i\colon \x[\X^{\Delta_j}_i]\in R^{D_j\Delta_j}_i}}\bigotimes_i R^{D_j\Delta_j}_i(\x[\X^{\Delta_j}_i])
    \end{align*}
    where $\x[\X^{\Delta_j}_i]\in R^{D_j\Delta_j}_i$ if and only if $\x[\X_i]\in R^{D_j}_i$ which only happens when
    $$\x[\X_i]\in R_{i,\gamma,\Z_{\gamma}}, \quad \forall \gamma = R_i\colon \cZ\xrightarrow{d}\Y\in \Gamma$$
    where $\Delta_j=\{R\colon \Z_{\gamma}\rightarrow \Y\mid \gamma=\cZ\xrightarrow{d}\Y\in \Gamma\}$.
    As each $R_i$ is partitioned into $\bigcup_{\Z\in \cZ}R_{i,\gamma,\Z}$ for $\gamma=\cZ\xrightarrow{d} \Y\in \Gamma$, there is exactly one $D_j$ for which $\x$ results in $\x[\X_i]\in R_i^{D_j}$ for all $i$.
    And for this database
    $$\sem{Q^{\Delta_j}(\var(Q))}^{D_j}(\x)=\sem{Q(\var(Q))}^D(\x)$$
    Consequently,
    \begin{align*}
        \bigoplus_{j}&\bigoplus_{\substack{\x\in \dom^{\var(Q)}, \x_0=\x[\X_0]\\ \forall i\colon \x[\X^{\Delta_j}_i]\in R^{D_j\Delta_j}_i}}\bigotimes_i R^{D_j\Delta_j}_i(\x[\X^{\Delta_j}_i]) \\
        &=\bigoplus_{\substack{\x\in \dom^{\var(Q)}, \x_0=\x[\X_0]\\ \forall i\colon \x[\X_i]\in R_i}}\sem{Q(\var(Q))}^{D}(\x)\\
        &=\sem{Q}^{D}(\x_0)
    \end{align*}
    Summarizing, the baseline algorithm goes through $\sem{Q^{\Delta_1}}, \sem{Q^{\Delta_2}}, \dots$ one after the other with constant delay.
    For each $\x^{\Delta_j}_j\in \sem{Q^{\Delta_j}}$ we encounter, $\sem{Q}(\x^{\Delta_j}_j[\X_0])$ is computed and output.
    Hence, this algorithm enumerates $\sem{Q}$ \textit{with} duplicates and constant delay after a linear-time preprocessing phase.
    This is sufficient to prove the theorem as the Cheater's Lemma \cite{DBLP:journals/tods/CarmeliK21} then ensures that there exists an algorithm that enumerates $\sem{Q}$ \textit{without} duplicates and constant delay after a linear-time preprocessing phase.
\end{proof}

\cordichotomyPc*

\begin{proof}
    Claim~(1) directly follows from Theorem~\ref{thm:pcLinear} and claims~(2)--(4) can be proven in exactly the same way as Theorem~\ref{thm:dichotomy}~(2)--(4) are proven.
    The only difference is that we have to apply the partition constraint version of Theorem~\ref{thm:lower} and Proposition~\ref{prop:existEmb} proven in Corollary~\ref{cor:lowerPc} and~\ref{cor:existEmbPc}, respectively.
\end{proof}

\section{Appendix for Section~\ref{sec:pc}}

\semiring*

\begin{proof}

     To prove this theorem, the only missing part is to adapt Theorem~\ref{thm:lower} such that the existance of a FD-respecting embedding $\phi\colon K_k\embs (Q,\Delta)$ s.t.\ $\phi^{-1}(\X_0)\subsetneq[k]$ implies that evaluating $Q$ as a SPQ over $D$ cannot be done with constant delay after $O(|D|^{k/\wed(\phi)-\epsilon})$ time preprocessing assuming the \ksring.
     (The case where $\phi^{-1}(\X_0)=[k]$ uses the same reduction starting from the \kenum as in the non-SPQ case.
     As we have to define annotations for SPQ, we can simply pick any element from $\S$ for that matter.
     We do not care what the annotation $\sem{Q}(\bm x)$ of an answer $\bm x\in \sem{Q}$ is in this case.)

     To that end, we proceed similar to before.
     Concretely, we show a reduction from the problem in the conjecture to the problem of enumerating $Q$.
     We begin by constructing the database $D_G$ where $D_G\vDash \Delta$.
     We use Lemma~\ref{lem:database} for that, this time using the semiring $\S$ itself.
     Due to Lemma~\ref{lem:database}, this construction takes $O(n^{wed(\phi)})$ time, and we are guaranteed that $|D_G|=O(n^{\wed(\phi)})$.

    Then, if we assume an oracle for $Q$ which uses $O(N^{k/\wed(\phi)-\epsilon})=O(n^{k-\epsilon})$ time for preprocessing, we can enumerate the tuples $\sem{Q}$ together with their annotations in $O(n^{k-\epsilon} + n^{|\phi^{-1}(\X_0)|})$ total time.
    Note that any tuple of $\sem{Q}^{D_G}$ is of the form
    $$\boldsymbol{t}=(\bv_0[\phi^{-1}(X)])_{X\in \X_0}$$
    where we pick $\bv_0\in V^{\phi^{-1}(\X_0)}$.
    Thus, there are at most $|V|^{|\phi^{-1}(\X_0)|}=n^{|\phi^{-1}(\X_0)|}< n^{k-1}$ of them.
    So, in time $O(n^{k-\epsilon})$, we can compute Equation~\eqref{eq:lem:sum} from Lemma~\ref{lem:database} which is exactly the sum the \ksring requires us to compute.
    Thus, this would violate the \ksring.
\end{proof}

\end{document}